\documentclass[11pt]{article}

\usepackage[a4paper,margin=2.5cm]{geometry}
\usepackage[T1]{fontenc}
\usepackage{lmodern}
\usepackage[english]{babel}
\usepackage{amsmath}
\usepackage{graphicx}
\usepackage{caption}
\usepackage{subcaption}
\usepackage[super,sort&compress,comma]{natbib}
\usepackage{authblk}
\usepackage{lineno}
\usepackage[hidelinks]{hyperref}
\usepackage{url}

\title{Magnetic texture enables cooperative switching in multicore nanoparticles for magnetic particle imaging}

\author[1,*]{Jonathan G. Coldstream}
\author[1]{Andrey A. Kuznetsov}
\author[2]{Deniz Mostarac}
\author[3,4]{Carlos M. Rinaldi-Ramos}
\author[1]{Sofia S. Kantorovich}
\affil[1]{Faculty of Physics, University of Vienna, Kolingasse 14--16, 1090 Vienna, Austria}
\affil[2]{School of Chemistry, University of Edinburgh, David Brewster Road, Edinburgh EH9 3FJ, United Kingdom}
\affil[3]{Department of Chemical Engineering, University of Florida, Gainesville, Florida 32611, United States}
\affil[4]{J.~Crayton Pruitt Family Department of Biomedical Engineering, University of Florida, Gainesville, Florida 32611, United States}
\affil[*]{Corresponding author: \href{mailto:jonathan.coldstream@univie.ac.at}{jonathan.coldstream@univie.ac.at}}
\date{}

\begin{document}

\maketitle

\begin{abstract}
\noindent
Multicore nanoparticles, assemblies of small magnetic grains, combine large total moments with fast N\'eel relaxation. Here, we show that the arrangement of the grains is itself a design parameter: magnetic texture, a shared easy-axis orientation of the grains, turns a multicore into a cooperative switch. We combine a statistical-mechanical theory, in which untextured multicores map onto a Maier--Saupe-type problem, with Brownian dynamics simulations that resolve both the rotation of the multicore and the N\'eel relaxation of its grains. Parallel texture raises the magnetisation above the Langevin curve and produces a double-peaked differential susceptibility, whereas random easy axes suppress the response. In alternating fields, textured multicores give a response peak 1.7 times taller and 28\% narrower, with an optimum at intermediate grain anisotropy. Intergrain dipolar coupling reduces these gains. In simulated magnetic particle imaging, texture roughly halves the field gradient needed for a given image accuracy.
\end{abstract}

\section{Introduction}

Magnetic multicores are hierarchical materials made of small magnetic particles, or `grains', held together in a larger structure.\cite{Gutierrez:2015, Bender:2017} The term is used for several different structures. The grains may be separated by a coating or spacer, such as a silica shell, or they may be fused together as in so-called nanoflowers. Because each grain is small, its moment can relax quickly by the N\'eel mechanism, while the multicore as a whole carries a large total moment.\cite{Eberbeck:2013, Ludwig:2014} Beyond the choice of material and grain size, the way the grains are arranged inside the particle, including their number, their separation, and the orientation of their easy axes, therefore, offers additional parameters for designing the magnetic response.

In this article, we focus on the orientation of the easy axes, which we call magnetic `texture'. The term is borrowed from crystallography, where it describes the distribution of grain orientations in a polycrystal. Here, it is used to describe the distribution of the easy axes of the grains within a multicore. Experimentally, multicores with correlated easy axes can be synthesised,\cite{Lartigue:2012, Hugounenq:2012, EgeaBenavente:2023, Kralj:2015} and exchange coupling between grains results in some cooperative motion which can be thought of as a natural form of texture.\cite{Lartigue:2012, Bender:2018} Recently, the initial magnetic susceptibility and the dynamic magnetic response of textured multicores have been studied.\cite{Kuznetsov:2023, Pyanzina:2025, Zverev:2026} Here, we ask how texture shapes the full nonlinear and time-dependent response at large fields, on which most applications of magnetic nanoparticles rely.

One technology in which textured multicore particles could have a significant impact is Magnetic particle imaging (MPI). First introduced in 2005,\cite{Gleich:2005} MPI leverages the nonlinear magnetisation of magnetic nanoparticles to produce an image.\cite{Weizenecker:2009, Saritas:2013, Knopp:2017} The technique is high resolution, $\sim1~\mathrm{mm}$ in preclinical imaging,\cite{Goodwill:2012, Knopp:2017} and quantitative as the signal scales linearly with particle concentration.\cite{Lu:2013, Zheng:2016} This has enabled preclinical applications such as cell tracking,\cite{Zheng:2016, Sehl:2021} cancer detection,\cite{Yu:2017} imaging of traumatic brain injury,\cite{Orendorff:2017} and image-guided magnetic hyperthermia.\cite{Tay:2018} Clinical MPI has a lower resolution of $\sim5~\mathrm{mm}$, comparable to that of other imaging modalities such as positron emission tomography and single-photon emission computed tomography, but has the advantage that it does not require radioactive tracers.\cite{Panagiotopoulos:2015, HarvellSmith:2022, Brenner:2007, SmithBindman:2025} Safety limits on the amplitude and frequency of AC fields and practical cost limits on producing strong gradient fields represent a significant barrier to improving the resolution of clinical MPI.\cite{Goodwill:2010, Saritas:2013} These limits are less restrictive in small-bore preclinical scanners, but scaling up to human sizes has proved challenging.\cite{Graeser:2019, Vogel:2023, Mason:2026} Other than improving hardware, designing better tracers is, therefore, one of the most feasible routes to improving MPI performance.\cite{Tay:2021, VelazquezAlbino:2025}

Current implementations of MPI often use superparamagnetic iron oxide nanoparticles (SPIONs) as tracers; one of the most common is Resovist, originally developed as a contrast agent for MRI.\cite{Gleich:2005, Eberbeck:2013, Ferguson:2015} Naively, the resolution of a magnetic tracer improves linearly with its magnetic moment, and thus with the cube of the core diameter.\cite{Goodwill:2010, Ferguson:2011, Shasha:2019} However, the gain from larger cores is limited by a so-called `relaxation wall'. Above a core diameter of roughly $25~\mathrm{nm}$ for magnetite, Brownian and N\'eel relaxation become slow enough to blur the MPI signal, although the exact size depends on the material and the measurement conditions.\cite{Croft:2012, Deissler:2014, Tay:2017} Engineered multicores, with large total magnetic moments and comparatively short N\'eel relaxation times, are now available as tracers specifically for MPI, improving the signal-to-noise ratio per unit mass of iron compared to other common tracers.\cite{Eberbeck:2013, Ludwig:2014, Vogel:2021} For example, Synomag consists of densely packed, fused iron oxide crystallites, 30 to 100~nm in total diameter, coated with different functionalised shells, such as dextran.\cite{Vogel:2021} The surface functionality is important as it allows selective binding of the tracers to different biological targets.\cite{Estelrich:2015, Khandhar:2017, RiveraRodriguez:2021} A second route around the relaxation wall exploits cooperative alignment between magnetic particles. Superferromagnetic iron oxide nanoparticles spontaneously assemble into chains in an applied field and switch sharply between magnetisation states in the AC field, which has been shown experimentally and computationally to dramatically improve the MPI response.\cite{Tay:2021, Zhao:2020, Schoenen:2025} However, these improvements rely on the self-assembly of chains, which depends strongly on the solvent and concentration of nanoparticles, and is, therefore, difficult to achieve in vivo.\cite{Tay:2021, Garlepp:2026} Superferromagnetic multicores have also been synthesised and tested in the context of MPI.\cite{Garlepp:2026}

\begin{figure}[tbp]
    \centering
    \begin{subfigure}[]{0.4\textwidth}
        \centering
        \includegraphics[width=\textwidth]{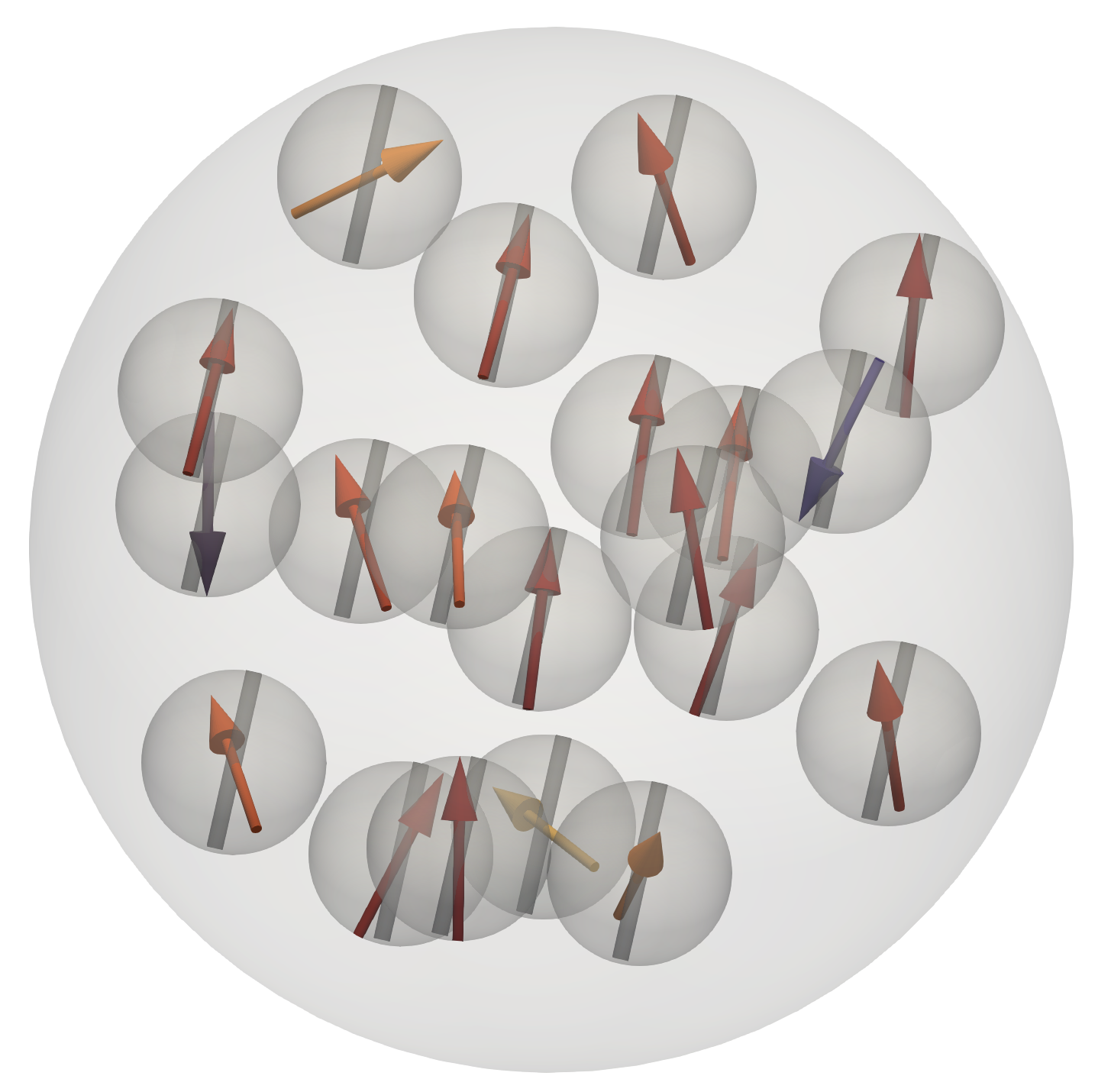}
        \caption{Parallel-textured}
    \end{subfigure}
    \hspace{5mm}
    \begin{subfigure}[]{0.4\textwidth}
        \centering
        \includegraphics[width=\textwidth]{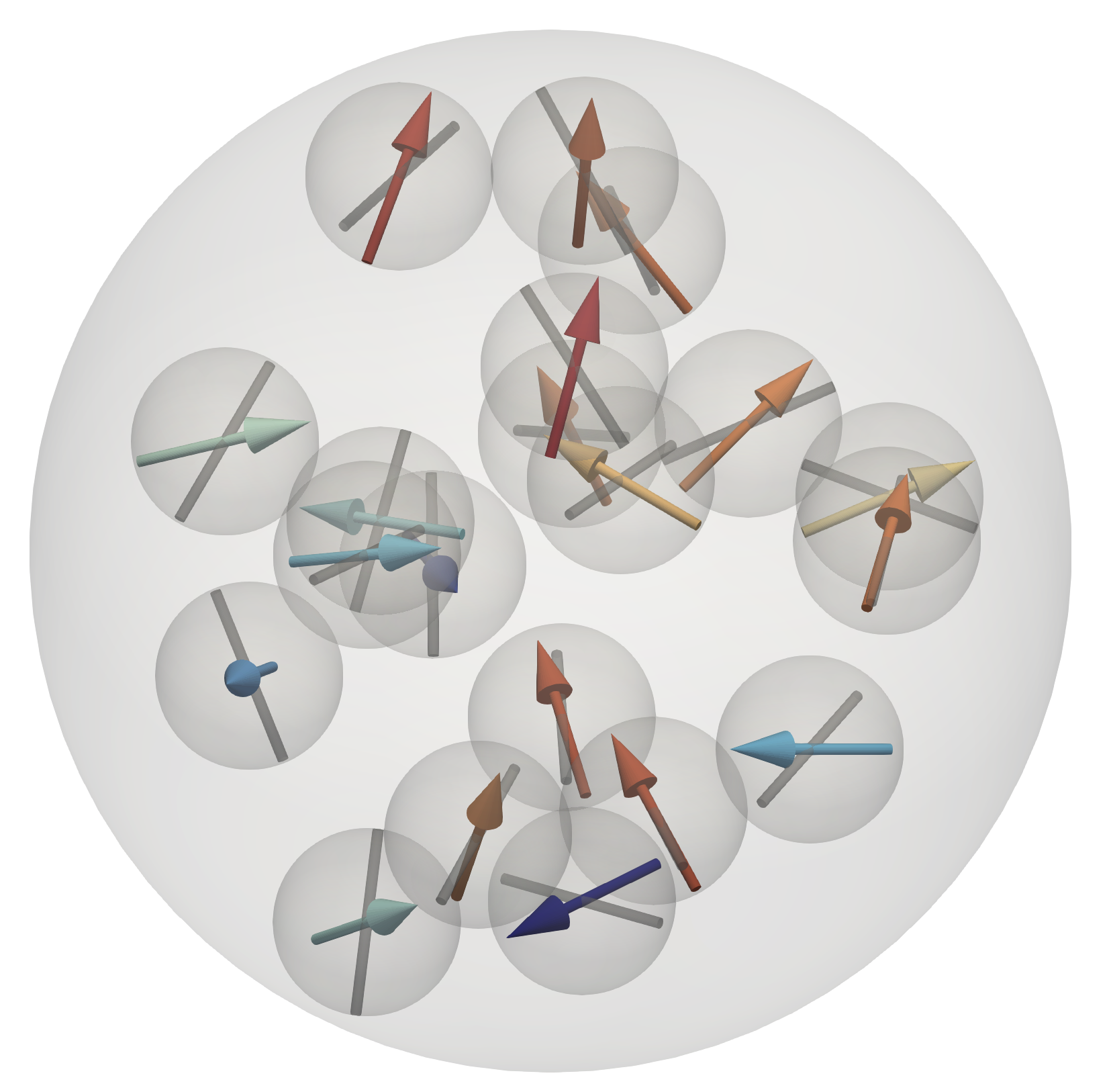}
        \caption{Untextured}
    \end{subfigure}
    \caption{Simulation snapshots of non-interacting (a) parallel-textured and (b) untextured magnetic multicores. Dipoles are coloured by their projection on the field direction, from red (aligned) to blue (anti-aligned); grey rods show the grain easy axes; the field points upwards. $N=20$, $\kappa=3.0$, $\xi = 2.0$.}
    \label{fig:MulticoreSnapshots}
\end{figure}

Texture builds in the cooperative alignment of dipoles into a single particle and the correlation of the grain easy axes becomes a property of the material rather than of its environment. We investigate the two extremes of easy-axis correlation: parallel-textured multicores, in which all grains share a single easy axis (Fig.~\ref{fig:MulticoreSnapshots}a), and untextured multicores, in which the easy axes are randomly oriented (Fig.~\ref{fig:MulticoreSnapshots}b). We derive theoretical expressions for the magnetisation curves of both architectures. For untextured multicores, the problem takes a form analogous to the Maier--Saupe theory of liquid crystals.\cite{Maier:1958, Maier:1959} We employ the egg model of magnetisation dynamics to capture both the Brownian relaxation of the multicore and N\'eel relaxation within the individual grains,\cite{Shliomis:1993} and characterise the multicores in terms of their static magnetisation curves and differential susceptibilities, as well as their tracer response in explicit dynamic simulations.\cite{Garraud:2018} Parallel-textured multicores are found to be much more responsive to an external magnetic field than their untextured counterparts. The shared easy axis allows the small grains to switch back and forth along it, creating a large change in dipole moment, but without the correspondingly long magnetic relaxation time. We find that there is an optimal grain anisotropy $\kappa$, beyond which the lengthening N\'eel relaxation time broadens the tracer response. Interactions between grains within the multicore are investigated and compared with their non-interacting counterparts.\cite{Them:2017, Moor:2022, Horno:2026} Finally, we translate these results into imaging performance in MPI and into design rules for the synthesis of textured multicores.

\section{Results}\label{sec:results}
\subsection{Multicore model}\label{sec:model}

We model each magnetic multicore particle with diameter $D$ using $N$ grains of diameter $d$. The relative positions of grains in the particle are random and chosen via random sequential addition. If a grain centre is within $d$ of another grain centre, its position is redrawn. Following recent work on similar magnetic multicore particles, we have chosen the volume fraction $\varphi = N (d/D)^{3} = 0.2$.\cite{Pyanzina:2025} This volume fraction gives multicores with realistic grain counts and diameters, for example, $N=50$ grains with $d=16~\mathrm{nm}$ give $D\approx100~\mathrm{nm}$. Each magnetic grain has its own easy axis, $\vec{n}_{i}$. The positions and easy axes of the grains are fixed within the frame of the particle. We consider two textures of magnetic multicore particle that we label parallel-textured and untextured. These are depicted in Fig.~\ref{fig:MulticoreSnapshots}a,b, respectively. The grains in parallel-textured particles share a single easy-axis orientation. The grains in an untextured particle have their easy axes uniformly distributed on the unit sphere. We recognise that an ideal parallel texture is an extreme that will be hard to reproduce experimentally, however, it provides a useful limiting case for the simulations and theory presented in this article.

The dipole orientations $\vec{e}_{i}$ are coupled to their respective easy axes, $\vec{n}_{i}$, using the egg model formulated by Shliomis and Stepanov.\cite{Shliomis:1993} The dipole is treated as a `yolk' undergoing rotation in a viscous medium, the `egg white'. The dipole undergoes translational motion with the particle, but is allowed to rotate independently of the particle's Brownian rotation. This model is equivalent to the overdamped limit of the Landau–Lifshitz–Gilbert (LLG) equation, in which the high-frequency precessional terms are neglected. These high frequency terms are irrelevant on the timescales of MPI.

\subsection{Statistical mechanics of textured and untextured multicores}\label{sec:Theory}

A multicore of non-interacting grains can be described using a statistical mechanical framework. The energy of a multicore particle containing $N$ grains with easy axes $\vec{n}_{i}$ is given by

\begin{equation}
    \frac{U}{k_{\mathrm{B}}T} = -\left[\sum_{i=1}^{N} \xi(\vec{e}_i\cdot\vec{h})+\kappa(\vec{e}_i\cdot\vec{n}_{i})^2\right].
\end{equation}

\noindent 
In this equation, $\vec{h}$ is the direction of the external field, $\xi=\mu_{0}\mu H/k_{\mathrm{B}}T$ is the Zeeman energy, and $\kappa=KV/k_{\mathrm{B}}T$ is the anisotropy energy, both relative to the thermal energy. 

The partition function of a magnetic grain, $i$, with a fixed easy axis, $\vec{n}_{i}$, is given by

\begin{equation}
    z_{i}(\xi,\kappa,u) = \int d\vec{e}_{i}\,\exp\left[\xi(\vec{e}_i\cdot\vec{h})+\kappa(\vec{e}_i\cdot\vec{n}_{i})^2\right].
\end{equation}

\noindent
The notation $\int d\vec{e}_i$ means integration over all orientations of $\vec{e}_i$. This integral depends on $\vec{h}$ and $\vec{n}_{i}$ only through the cosine of the angle between them, $u_{i} = (\vec{h}\cdot\vec{n}_{i})$. The corresponding single-grain magnetisation, labelled $m_{1}$, is given by

\begin{equation}
    m_{1} = \frac{\partial \ln z_{i}(u)}{\partial \xi}. 
\end{equation}

\noindent
This is the magnetisation of a single grain whose easy axis makes an angle $\arccos{(u)}$ with the field direction.

Here, we are interested in a multicore with $N$ easy axes $\vec{n}_{i}$ that are fixed in the frame of the particle. We use the convention that the easy axes are fixed and average over all orientations of the field direction $\vec{h}$. This is mathematically equivalent to a multicore rotating freely in a fixed field. If the grains do not interact, the total partition function $Z$ can be written as a product of the individual grains' partition functions,

\begin{equation}\label{eqn:MulticorePartition}
    Z = \int d\vec{h}\,\prod_{i=1}^{N} z_{i}(u_{i}).
\end{equation}

As above, the average magnetisation is given by,

\begin{equation}\label{eqn:MulticoreMagnetisation}
    \langle m \rangle = \frac{1}{N} \frac{\partial \ln Z}{\partial \xi} = 
    \frac{1}{N} \frac{\int d\vec{h}\,\sum_{i=1}^{N} m_{1,i} \prod_{j=1}^{N} z_{j}}{\int d\vec{h} \prod_{j=1}^{N}z_{j}}
\end{equation}

\noindent
This is a general expression for a single multicore of non-interacting grains. Each grain contributes its individual magnetisation $m_{1,i}$ weighted by $\prod_{j=1}^{N}z_{j}$ to the total magnetisation.

For the case of parallel-textured multicores, all of the easy axes are aligned, $u_{i} = u_{j} = u$, and we can write,

\begin{equation}\label{eqn:MagnetisationAligned}
    \langle m \rangle = \frac{\int_{0}^{1} du\, m_{1} z^{N}}{\int_{0}^{1} du\,z^{N}}.
\end{equation}

For untextured multicores it is possible to expand the distribution of easy axes in terms of Legendre polynomials. If we discard terms of fourth order and above, we find the expression

\begin{equation}\label{eqn:UntexturedPartition}
     Z \simeq e^{N\mathcal{F}_{0}}\int_{0}^{1}dc\,e^{\mathcal{K}P_{2}(c)},
\end{equation}

\noindent where $\mathcal{K} = 5NS\mathcal{F}_2$ and $c$ is the cosine of the angle between the director of the easy-axis distribution, $\vec{\nu}$, and the field. The integral has the same form as in the Maier--Saupe theory of liquid crystals.\cite{Maier:1958, Maier:1959} $S$ is the uniaxial order parameter of the easy axes. $\mathcal{F}_0$ and $\mathcal{F}_2$ are the free energies corresponding to the $0^{\mathrm{th}}$ and $2^{\mathrm{nd}}$ moments of the Legendre expansion. The corresponding magnetisation has the form,

\begin{equation}\label{eqn:MagnetisationRandom}
    \langle m \rangle = \mathcal{M}_{0} + 5S\mathcal{M}_{2}\langle P_{2}\rangle_{\mathcal{K}}.
\end{equation}

\noindent Similarly, $\mathcal{M}_0$ and $\mathcal{M}_2$ are the components of magnetisation associated with the $0^{\mathrm{th}}$ and $2^{\mathrm{nd}}$ moments of the Legendre expansion, and $\langle P_{2}\rangle_{\mathcal{K}}$ is the average alignment of the director with the field, which has a closed form given in Supplementary Note~1. The average value of $S$ for $N$ randomly oriented uniaxial objects was derived by Eppenga and Frenkel\cite{Eppenga:1984} and has the form,

\begin{equation}\label{eqn:OrderParameter}
    \langle S\rangle \approx \frac{s_1}{\sqrt{N}} + \frac{s_2}{N}.
\end{equation}

\noindent
Fitting to randomly sampled textures, we find that $s_1=0.801$ and $s_2=0.126$ (compared to $s_1^{\mathrm{EF}}=0.866$ and $s_2^{\mathrm{EF}}=0.167$ in Eppenga--Frenkel). In the theoretical curves, $S$ in Eq.~(\ref{eqn:MagnetisationRandom}) is replaced by this average, $\langle S\rangle$. The first term in Eq.~(\ref{eqn:MagnetisationRandom}) is the limit when $N\rightarrow\infty$, or equivalently an immobilised ensemble of easy axes. This term is always below the Langevin curve. The second term is the correction from the `ordering' of a finite set of randomly distributed easy axes, whose strength decays with $N$ according to Eq.~(\ref{eqn:OrderParameter}). A full derivation of Eq.~(\ref{eqn:MagnetisationRandom}) is given in Supplementary Note~1.

\subsection{Texture lifts the magnetisation above the Langevin curve}\label{sec:NIMagnetisation}

\begin{figure}[tbp]
    \centering
    \includegraphics[width=1.0\linewidth]{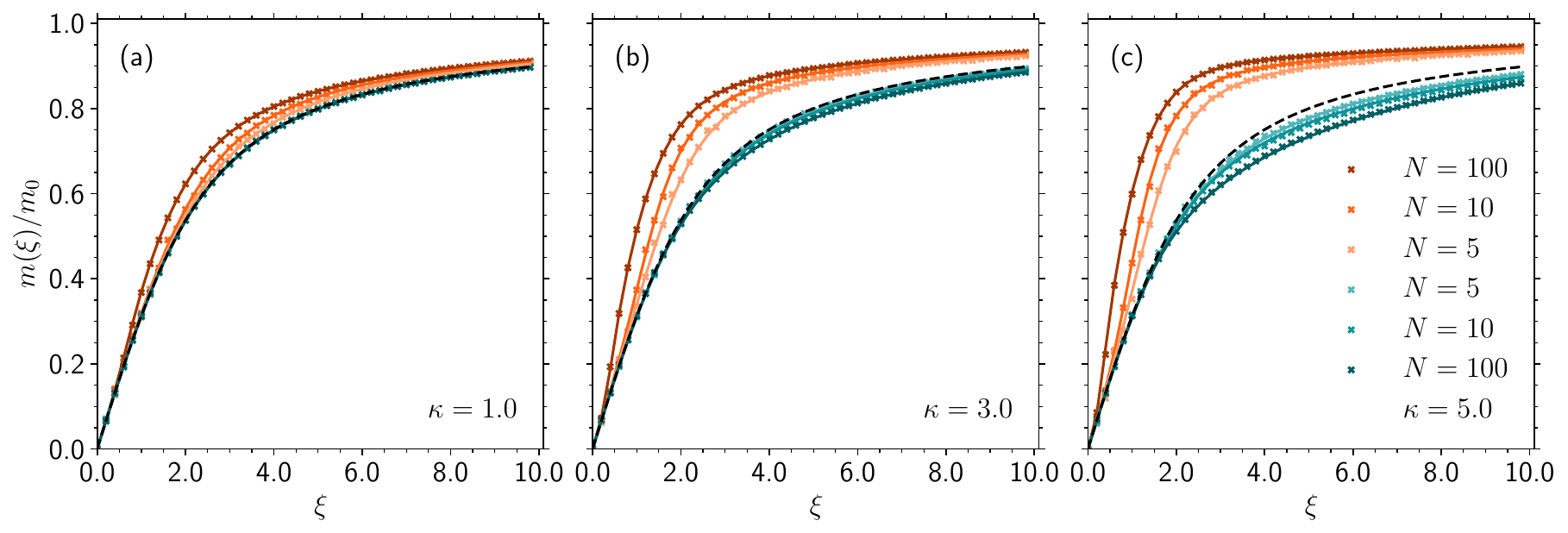}
    \caption{The dependence of magnetisation on field strength for different numbers of grains in the multicore. Panels (a), (b), and (c) correspond to magnetic anisotropies of $\kappa=1.0$, $3.0$, and $5.0$, respectively. Orange: parallel-textured; blue: untextured; darker shades correspond to larger $N$. $m_0$ is the saturation magnetisation, with all dipoles aligned with the field. The crosses show simulated results; the orange lines are numerical evaluations of Eq.~(\ref{eqn:MagnetisationAligned}). The solid blue lines are numerical evaluations of Eq.~(\ref{eqn:MagnetisationRandom}). The black dashed line shows the Langevin function.}
    \label{fig:NIMagnetisation}
\end{figure}

Figure~\ref{fig:NIMagnetisation} plots $\langle m(\xi)\rangle = (1/N)\sum_{i=1}^{N} e_{z, i}$, averaged over time and independent simulations, against $\xi = \mu_{0}\mu H/k_{\mathrm{B}}T$ for $\kappa = 1, 3, 5$. Small crosses are simulation results, solid orange lines are Eq.~(\ref{eqn:MagnetisationAligned}) and solid blue lines are Eq.~(\ref{eqn:MagnetisationRandom}). The magnetisation of textured multicores with a single easy axis lies above the Langevin curve, and that of untextured multicores lies below it. The central theme of this section is that, in the absence of interactions, the texture and the field work together in textured multicores to orient the dipoles in the field direction. In the untextured case, the easy axes pull the dipoles away from the field direction, as the multicore as a whole is not able to satisfy every dipole at once. The coupling between the dipoles and the texture is set by the anisotropy, $\kappa$. In the limit $\kappa\rightarrow0$, the dipoles rotate freely and we recover the Langevin curve.

For textured multicores at low field strengths, $\xi \ll 1$, the slope initially follows the Langevin value of $\chi_0 = 1/3$ before increasing significantly. This is the effect of the common easy axis. In the absence of a field, each grain has two equivalent energy minima, with its dipole parallel or antiparallel to its easy axis. For many dipoles sharing a common easy axis, the net moment of the grains rotates the whole multicore, and with it the shared easy axis, towards the field. This, in turn, exerts an extra restoring torque on each dipole in the direction of the magnetic field. The strength of this restoring torque is proportional to $\kappa$ and, therefore, higher values of $\kappa$ deviate more from the Langevin case. The effect increases monotonically with $N$, as the distribution of the shared easy axis narrows around the field direction. This is the $z^N$ term in Eq.~(\ref{eqn:MagnetisationAligned}). In summary, for larger values of $N$, the easy axis spends more time closer to the field direction, and, therefore, the dipole moments do the same.

Untextured multicores show the opposite effect. Here, the order of the easy axes, $\langle S\rangle\propto N^{-1/2}$, is a finite-size effect that vanishes as $N\rightarrow\infty$. Small values of $\kappa$ effectively follow the Langevin curve, as the dipoles are practically decoupled from their easy axes. Higher values of $\kappa$ reduce the magnetisation, as the dipoles are held near their easy axes that point in random directions and are fixed in the particle frame. Increasing $N$ also decreases the magnetic response. This effect can be understood through Eq.~(\ref{eqn:MagnetisationRandom}). A multicore with an infinite number of easy axes would have no preferred direction, and the second term in Eq.~(\ref{eqn:MagnetisationRandom}) goes to 0. The finite number of easy axes introduces a favoured direction whose magnitude scales according to Eq.~(\ref{eqn:OrderParameter}). This favoured direction can align with the field and thus increase the magnetisation in proportion to $\langle S \rangle$.

\subsection{A double-peaked differential susceptibility}\label{sec:PSF}

\begin{figure}[tbp]
    \centering
    \includegraphics[width=0.7\linewidth]{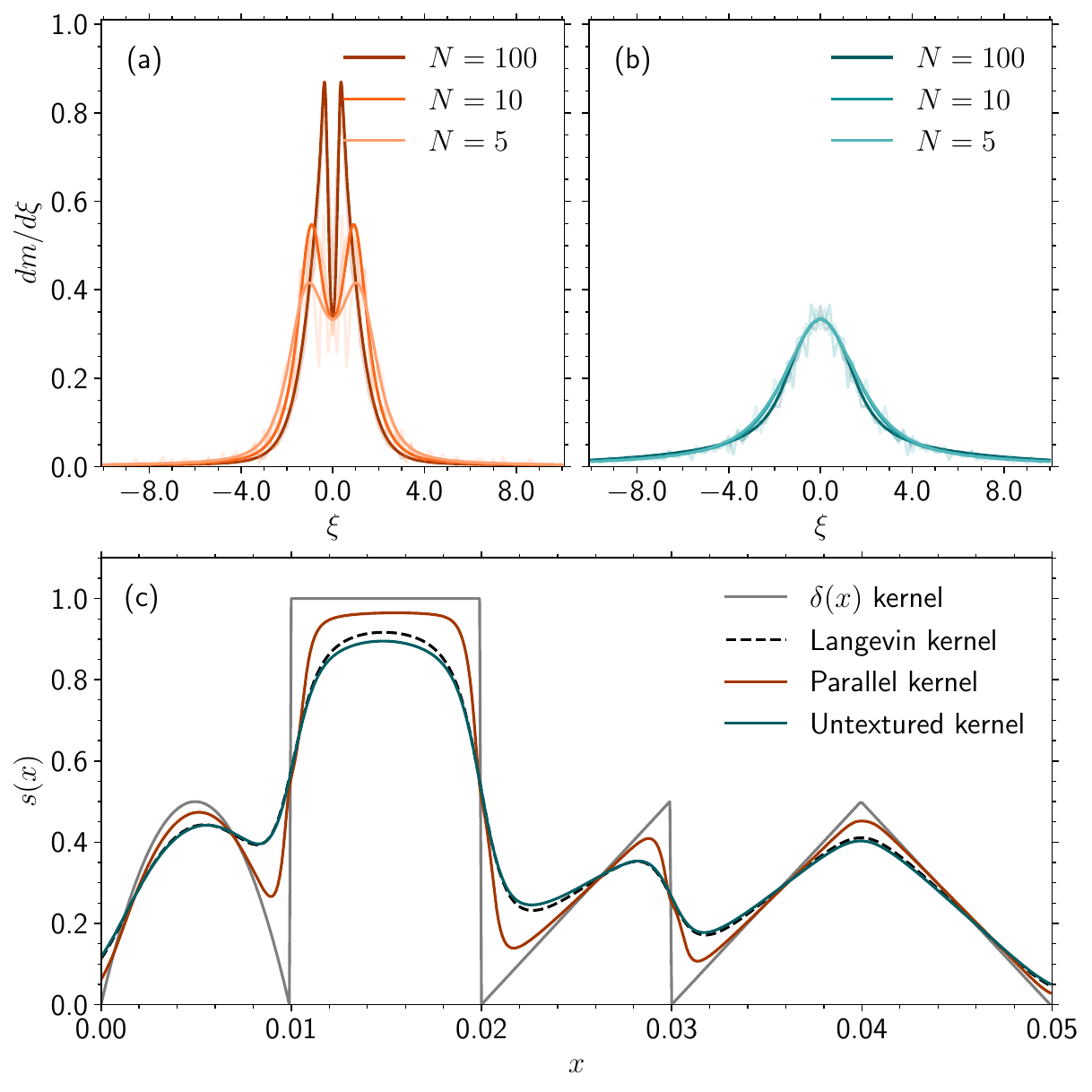}
    \caption{PSFs of (a) parallel-textured and (b) untextured multicores with different numbers of grains, $\kappa = 5$. (c) Expected X-space MPI signal from a test distribution for parallel-textured, untextured and Langevin particles; the ideal signal corresponds to convolution with a $\delta$-function kernel. In this example, $\kappa=5$, $N=10$ and $\mu_{0}G = 1~\mathrm{T\,m^{-1}}$. Each feature of the test distribution is approximately $1~\mathrm{cm}$ wide, similar to the distribution used in the original X-space MPI publication.\cite{Goodwill:2010}}
    \label{fig:NIPSFandConvolution}
\end{figure}

The sharpness of the magnetic response is captured by the differential susceptibility, $dm/d\xi$. This is also the quantity that sets the resolution of MPI. In X-space MPI, which reconstructs the image directly in real space,\cite{Goodwill:2010, Goodwill:2012} the image of a point source is set by the point spread function (PSF). In the simplest case, where the tracer responds instantaneously to the field, the one-dimensional PSF is proportional to $dm/d\xi$ evaluated at the local field, $\xi=kGx$, where $G$ is the field gradient.\cite{Goodwill:2010} This neglects relaxation but captures the essential point that a taller, narrower PSF gives a sharper image at a given gradient. Figure~\ref{fig:NIPSFandConvolution}a,b show the PSFs of parallel-textured and untextured multicores for different $N$. The parallel-textured multicores show a striking double peak with $dm/d\xi|_{\xi=0}=1/3$. The two peaks reflect the two allowed states of the grains along the shared easy axis. At $\xi=0$ both states are equally populated. As $\xi$ increases, the antiparallel minimum becomes unstable, and the grains switch into the parallel state, giving a steep rise on either side of $\xi=0$. The height and sharpness of the peaks increase with $N$. We also expect the switching field, and hence the separation of the peaks, to increase with $\kappa$. The height and sharpness of the peaks increase with $N$ and $\kappa$. Untextured multicores show a single peak with a maximum value of $1/3$. For $N=100$ this is less than half that of the parallel-textured case. Neglecting N\'eel relaxation is a reasonable approximation at typical drive frequencies, $f\tau_{\mathrm{N\acute{e}el}}\approx0.02$ for $\kappa=5$ at $25~\mathrm{kHz}$, and the effect of finite relaxation times is tested explicitly with dynamic simulations below. 

Figure~\ref{fig:NIPSFandConvolution}c shows what the double peak means for an image. In the X-space formulation of MPI, the image of a tracer distribution is its convolution with the PSF, mapped from field to position via $\xi = kGx$~\cite{Goodwill:2010}. For $\kappa = 5$, $N = 10$, and $\mu_0 G = 1\,\mathrm{T\,m^{-1}}$, the parallel-textured kernel reproduces the flat tops and sharp edges of the test features more faithfully than the Langevin kernel, whereas the untextured kernel performs slightly worse than the Langevin one. We quantify this image accuracy as a function of the field gradient in the section \emph{Implications for magnetic particle imaging}.

\subsection{Cooperative switching in alternating fields and an optimal anisotropy}\label{sec:NITR}

\begin{figure}[tbp]
    \centering
    \includegraphics[width=1.0\linewidth]{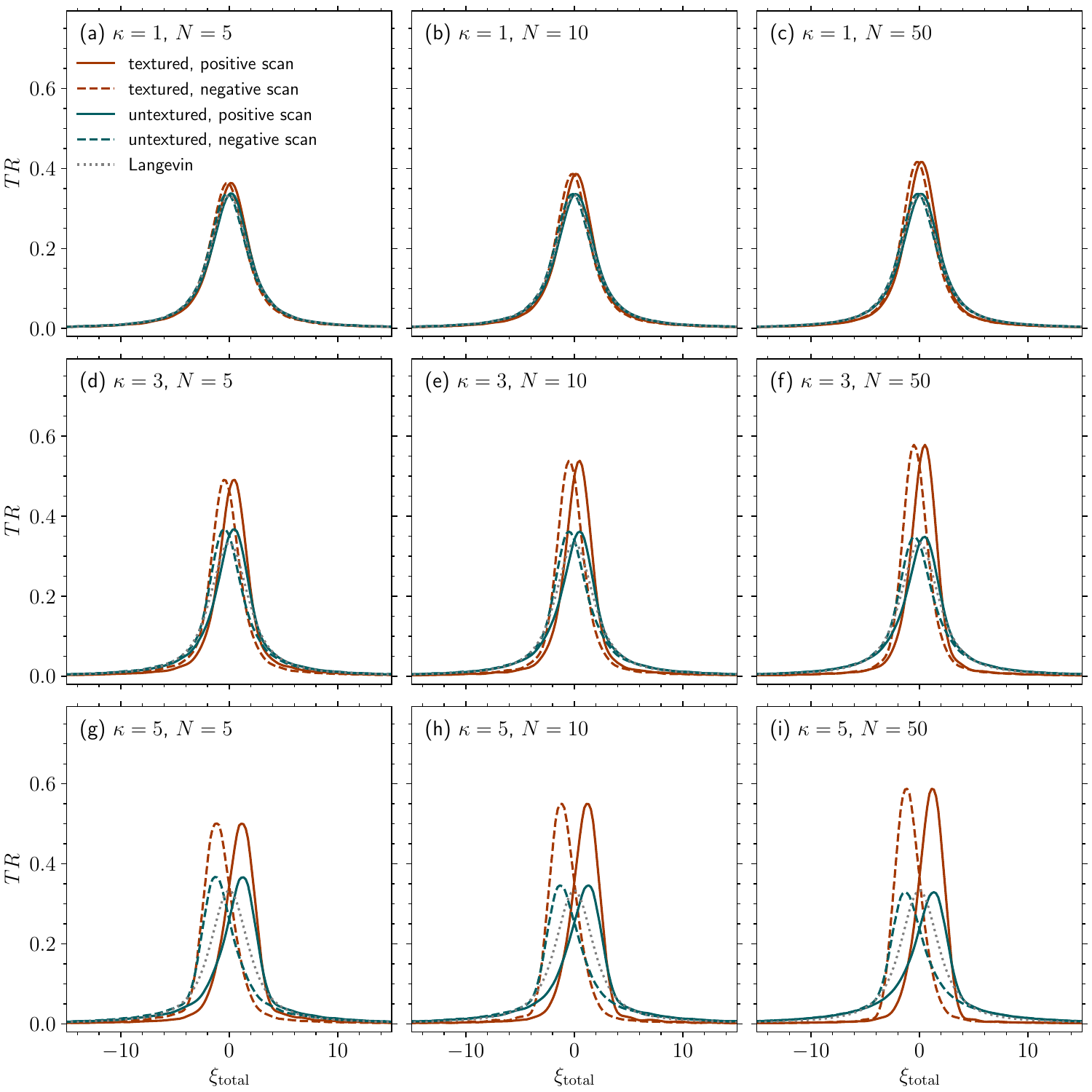}
    \caption{Tracer response (TR) as a function of the total field, $\xi_{\mathrm{total}}$, for different combinations of $N$ and $\kappa$. Orange lines correspond to parallel-textured multicores; blue lines correspond to untextured multicores. Solid and dashed lines are the positive and negative scans, respectively. The static Langevin response is shown for reference as a dotted line. Rows correspond to fixed $\kappa$ and columns to fixed $N$.}
    \label{fig:TracerResponse}
\end{figure}

To test the multicores under dynamic conditions, we simulate them in an oscillating drive field with an additional constant bias, which represents the position of the multicore relative to the field-free point, $\xi(t) = \xi_{\mathrm{b}} + \xi_{0}\cos(2\pi f t)$. The bias was varied between $\xi_{\mathrm{b}}=0$ and $\xi_{\mathrm{b}}=20$ in increments of $\Delta\xi_{\mathrm{b}} = 1$, with $\xi_0=10$. From these simulations, we obtain the tracer response, $\mathrm{TR}=(\partial M/\partial \xi)=(\partial M/\partial t)/(\partial\xi/\partial t)$. The tracer response is the dynamic equivalent of the PSFs shown in Fig.~\ref{fig:NIPSFandConvolution}a,b. It is the velocity-compensated MPI signal as a function of the position of the field-free point relative to the particle, and in the limit $f\rightarrow0$ it is equivalent to the static PSF. At realistic frequencies, Brownian and N\'eel relaxation times mean the response lags behind the field. This also has the consequence of splitting the signal into two parts, the `positive' and `negative' scans. These correspond to $(\partial\xi/\partial t)$ greater than 0, and less than 0, respectively.

Figure~\ref{fig:TracerResponse} plots TR as a function of the total field, $\xi_{\mathrm{total}} = \xi_{\mathrm{b}} + \xi_{0}\cos(2\pi f t)$, for different combinations of $N$ and $\kappa$, following the method described in Methods. The Brownian rotation time of a multicore is large compared with $1/(2\pi f)$. For the smallest multicores, $N=5$ (Fig.~\ref{fig:TracerResponse}a,d,g), $2\pi f\tau_\mathrm{B} = 5.5$, meaning the multicore orientation can only diffuse slightly on the timescale of a field period. For magnetic relaxation, $1/\tau = 1/\tau_{\mathrm{B}} + 1/\tau_\mathrm{N\acute{e}el}$, and, as $\tau_\mathrm{B}\propto N$, larger multicores barely rotate on the timescale of a field cycle, so N\'eel relaxation dominates. This is confirmed by looking down the columns in Fig.~\ref{fig:TracerResponse}: the peaks split further apart as $\kappa$ and, therefore, $\tau_\mathrm{N\acute{e}el}$ increase.

The textured multicores show a much taller and narrower peak than the untextured multicores. For $\kappa=3$ and $N=50$ (Fig.~\ref{fig:TracerResponse}f) the parallel-textured multicores have $\mathrm{TR}_{\mathrm{max}}=0.58$ and $\mathrm{FWHM}=2.65$ (in units of $\xi$), compared with $0.35$ and $3.70$ for untextured multicores and $1/3$ and $4.17$ for the Langevin response. The textured peak is thus $1.7$ times taller and $28\%$ narrower than the untextured one. Textured multicores require only a small bias field to align with the field axis and, owing to their large $\tau_\mathrm{B}$, cannot reorient on the timescale of a field cycle. They, therefore, act effectively as switches between `up' and `down' states. Once the drive field crosses the threshold, the dipoles swap to the other orientation, resulting in a sharp tracer response curve. This effect is smaller for smaller $N$, as the multicore is less strongly aligned with the orienting field. The same is true for smaller values of $\kappa$. Interestingly, the FWHM of the $\kappa=3$ case (Fig.~\ref{fig:TracerResponse}d--f) is smaller than that of the $\kappa=5$ case (Fig.~\ref{fig:TracerResponse}g--i). This is due to the competing effects of grain anisotropy. Larger $\kappa$ aligns the multicore texture more strongly with the field, but also increases the N\'eel relaxation time and thereby broadens the TR. With $\kappa=3$, the multicore already gains most of the alignment benefit, and increasing $\kappa$ further only delays the dipole relaxation. This suggests that an optimal grain anisotropy exists and, therefore, an optimal combination of grain size and material for synthesising textured multicores.

Untextured multicores show much less dramatic effects. The TR is close to the Langevin response other than the peak splitting. As in the textured case, this is almost entirely caused by N\'eel relaxation. The peak of the curve is close to the Langevin tracer response $\mathrm{TR} = 1/3$, which is expected from the static magnetisation curves. The higher-than-Langevin response for low $N$ and high $\kappa$ arises because the randomly distributed easy axes still have a small favoured direction, so the alignment and switching effect also influences the TR. This can be seen by comparing Fig.~\ref{fig:TracerResponse}g,i. As the number of grains increases, the favoured direction weakens, $\langle S\rangle\propto N^{-1/2}$, as expected from the central limit theorem, and, therefore, the alignment with the field axis is also weaker.

\subsection{Intergrain dipolar coupling competes with texture}\label{sec:IMag}

\begin{figure}[tbp]
    \centering
    \includegraphics[width=1.0\linewidth]{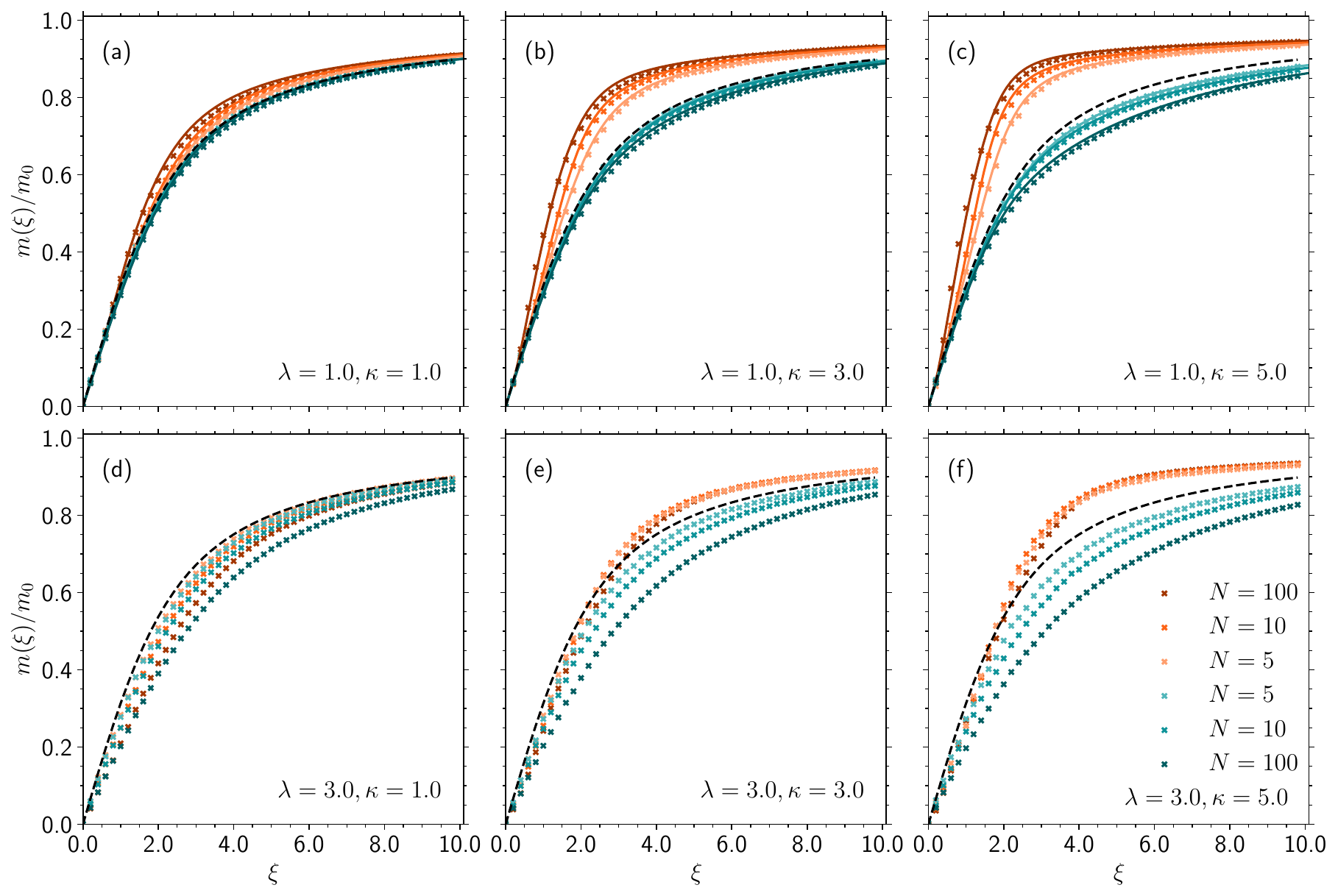}
    \caption{The dependence of magnetisation on field strength for different numbers of grains in the multicore with (a)--(c) $\lambda=1.0$ and (d)--(f) $\lambda=3.0$. The individual panels correspond to the labelled values of $\kappa=1.0$, $3.0$, and $5.0$. The crosses show simulated results; the orange lines in panels (a)--(c) are the modified mean-field theory applied to Eq.~(\ref{eqn:MagnetisationAligned}), and the solid blue lines in panels (a)--(c) are the same theory applied to Eq.~(\ref{eqn:MagnetisationRandom}). The black dashed lines are the Langevin function.}
    \label{fig:IMagnetisation}
\end{figure}

Figure~\ref{fig:IMagnetisation} plots the magnetisation curves for multicores with dipolar coupling parameter (defined in Methods) $\lambda=1.0$ (Fig.~\ref{fig:IMagnetisation}a--c) and $\lambda=3.0$ (Fig.~\ref{fig:IMagnetisation}d--f). We consider $\lambda=1$ and $\lambda=3$ as representative of weak and moderately strong interactions, respectively. There is now a competition between the interactions and the texture. Dipolar interactions reduce the magnetisation, as the dipoles favour head-to-tail and flux-closing arrangements that they cannot achieve by moving, since their positions are fixed within the particle. Parallel texture, as in the non-interacting case, increases the magnetisation, while the random easy axes of untextured multicores reduce it relative to the Langevin function. The total response depends on the balance between $\lambda$ and $\kappa$.

The modified mean-field (MMF) predictions for $\lambda = 1$ are shown alongside the simulations in Fig.~\ref{fig:IMagnetisation}a--c. For $\lambda=1$ and textured multicores (Fig.~\ref{fig:IMagnetisation}a--c), the MMF slightly underestimates the magnetisation at low fields, $\xi<1$, and slightly overestimates it at high $\xi$. The MMF assumes that every grain feels the same internal field, whereas grains at the surface of a multicore have fewer neighbours than those in the centre. The approximation is, therefore, least accurate for small multicores, where most grains lie at the surface, and improves as $N$ increases. Despite this, MMF reproduces the $\lambda=1$ simulations well for all $\kappa$ and $N$ studied, with no fitting parameters. The effect of including interactions is to decrease the magnetisation at a given field strength, as the grains orient towards one another, rather than towards the field. The effect is less pronounced in untextured multicores, as their easy axes are already randomly oriented, and this provides some closure of the magnetic flux.

Figure~\ref{fig:IMagnetisation}d--f show the magnetisation curves for $\lambda=3$ with different values of $\kappa$ and $N$. The MMF is successful at predicting the initial susceptibilities but breaks down at $\xi > 1.0$ (not shown). It is probable that adding higher-order terms to the effective field would improve the fit. Figure~\ref{fig:IMagnetisation}d shows the case of moderately strong intergrain interactions and weak magnetic anisotropy. For $\kappa=1$ (Fig.~\ref{fig:IMagnetisation}d), the magnetisation is below the Langevin curve for all $N$, with untextured multicores less magnetised than their textured counterparts. Here, $\lambda > \kappa$, and so the texture has a comparatively small effect. As $N$ increases, $\varphi_{\mathrm{eff}}$ rises from 0.08 at $N=5$ to 0.14 at $N=100$. The Langevin susceptibility of the grains, $\chi_L = 8\lambda\varphi_{\mathrm{eff}}$, increases accordingly and, therefore, so does the strength of the interactions. The effect of the texture is the same but stronger with $\kappa = 5$. The textured particles cross the Langevin curve at approximately $\xi = 1.5$, and the untextured particles have an even smaller magnetic response.

In summary, dipole--dipole interactions between grains reduce the magnetic response of multicores and oppose the effect of the field and the parallel texture. Grain--grain interactions should, therefore, be kept to a minimum when synthesising magnetic multicores for MPI. For example, uncoated 16~nm magnetite particles (approximately $\kappa=5$ in our units) have $\lambda\approx6$. To achieve $\lambda=1$, a non-magnetic coating approximately 6.5~nm thick is needed. This is achievable with modern synthetic methods, such as those of Horno et al., who synthesised nanoparticles with silica shells up to 27~nm thick.\cite{Horno:2026}

\subsection{Dipolar coupling reduces the dynamic response}\label{sec:ITR}

\begin{figure}[tbp]
    \centering
    \includegraphics[width=\linewidth]{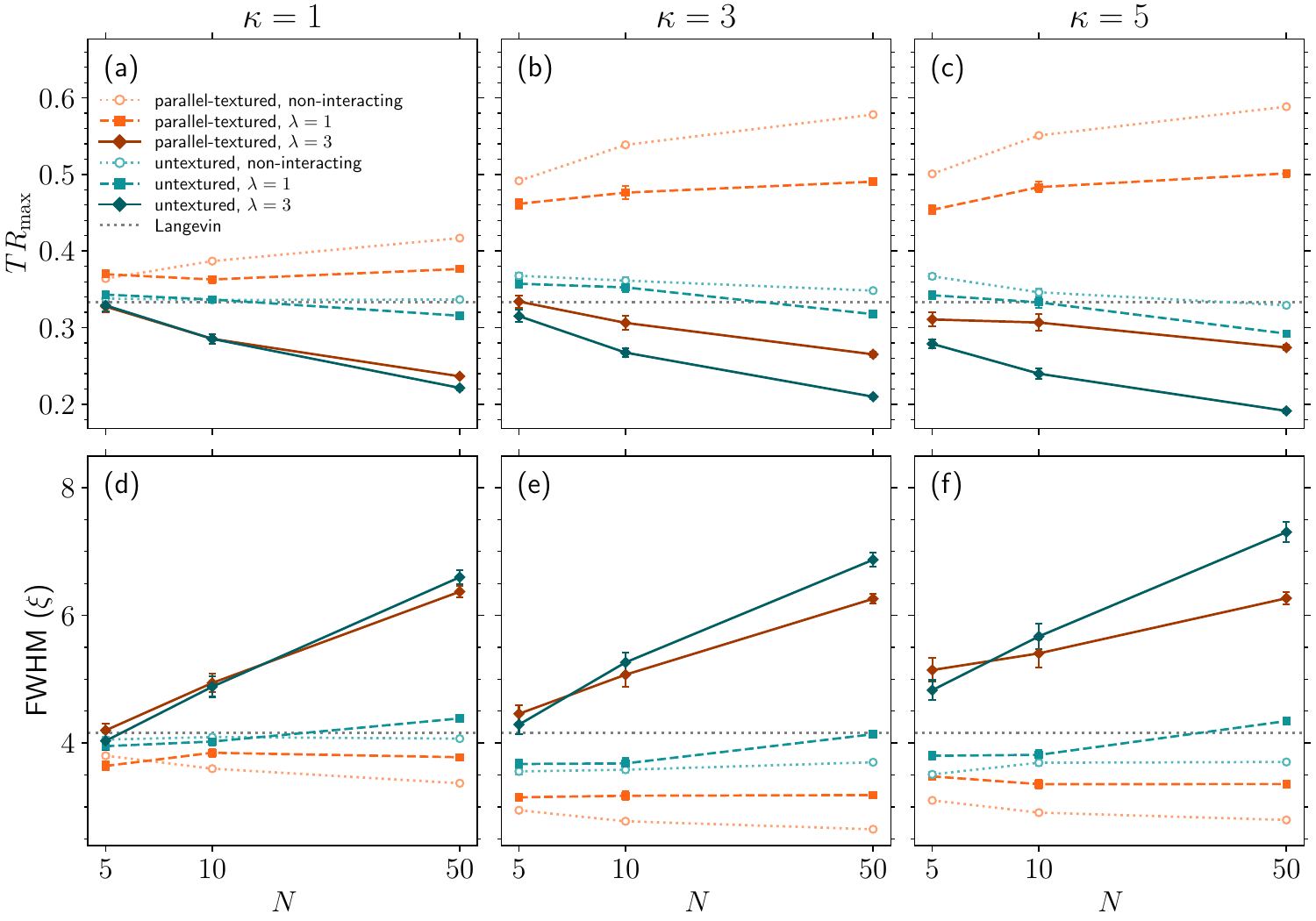}
    \caption{(a)--(c) Tracer response peak heights and (d)--(f) FWHM as a function of $N$; columns correspond to $\kappa=1$, $3$ and $5$. Orange: parallel-textured; blue: untextured. Dotted lines: non-interacting; dashed lines: $\lambda=1$; solid lines: $\lambda=3$. The black dotted line shows the Langevin response of a single particle.}
    \label{fig:InteractingTRMetrics}
\end{figure}

Figure~\ref{fig:InteractingTRMetrics} summarises the TR peak intensity and FWHM for every combination of $N$, $\kappa$ and $\lambda$ studied, and serves as a design map for textured multicores. Non-interacting systems always have a taller, narrower peak than interacting systems, within error. For $\kappa=3$ and $\kappa=5$, weakly interacting parallel-textured multicores show $\mathrm{TR}_\mathrm{max}$ increasing with $N$; however, the peaks are not as tall as in the non-interacting case. Increasing $\kappa$ from 1 to 3 (Fig.~\ref{fig:InteractingTRMetrics}a,b) increases the peak intensity, as the texture has a greater effect. Going from $\kappa=3$ to $\kappa=5$ (Fig.~\ref{fig:InteractingTRMetrics}b,c) does not give the same gain in peak intensity, as the longer N\'eel relaxation time broadens the peak, making it shorter and wider. As in the non-interacting case, this gives the lowest FWHM at $\kappa=3$ (Fig.~\ref{fig:InteractingTRMetrics}e), and this result is retained for $\lambda=1$. The values at $N=5$ are generally closer to the non-interacting case, as a grain in a small multicore has fewer neighbours and so interactions do not play such a strong role in its properties.

With moderately strong interactions, $\lambda=3$, the multicores exhibit very different behaviour, with peak heights at or below, and peak widths above, the Langevin reference in all cases. The trend in peak heights and widths is reversed with stronger interactions. The peak of parallel-textured TR gets shorter and broader with increasing multicore size (Fig.~\ref{fig:InteractingTRMetrics}a--f). The increasing size means that each grain has more neighbours, and the grain--grain interactions have a greater demagnetising effect. The anisotropy of the grains also matters less with stronger interactions. The likely reason is that, with $\lambda=3$, the grains favour flux closure that the field has to overcome before the multicores begin to respond. This lowers the initial susceptibility and, therefore, the tracer response. Figure~\ref{fig:IMagnetisation}d--f supports this, showing reduced initial susceptibility in all cases with $\lambda=3$.

In summary, these results indicate that grain--grain interactions impair the MPI response of textured and untextured multicore tracers and should be minimised. It is important to note that, here, we scan across $\xi$ rather than $H$ to isolate the effect of the particle interactions. In general, particles with larger $\lambda$ will also have a greater magnetic response as $\lambda\propto\mu^2$, but the interactions between particles remove some of the expected gain from increasing the magnetic moment of the grains.

\subsection{Implications for magnetic particle imaging}\label{sec:MPI}

\begin{figure}[tbp]
    \centering
    \includegraphics[width=1.0\linewidth]{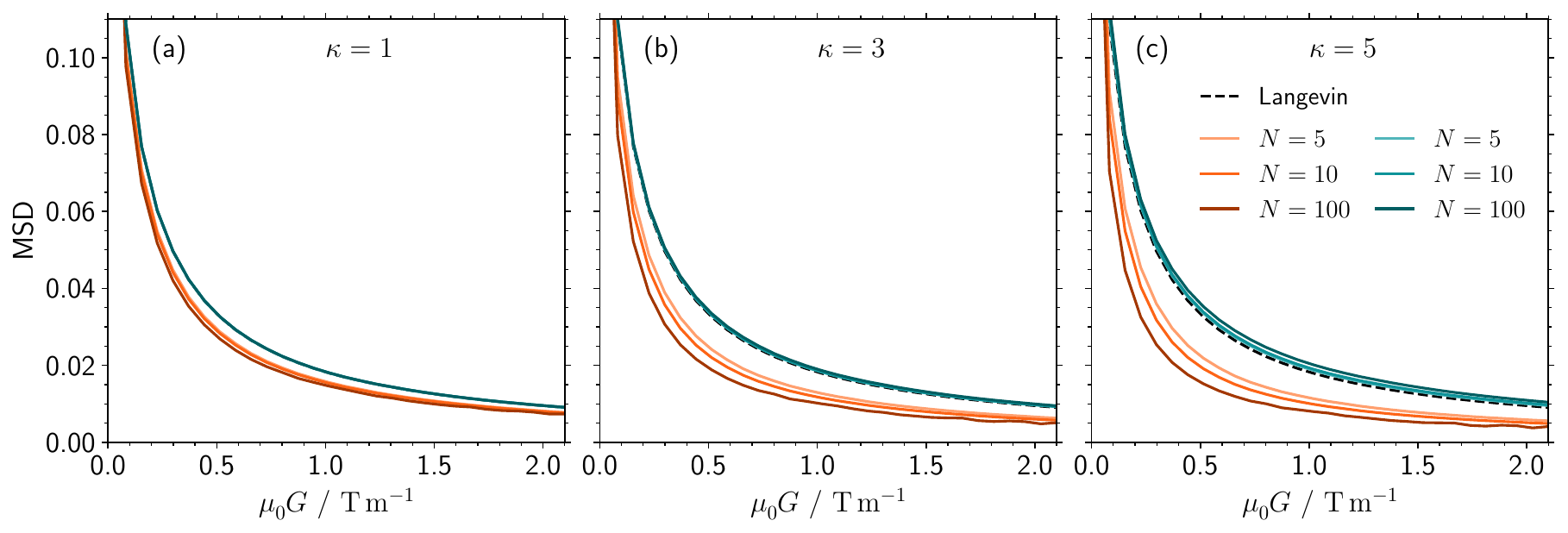}
    \caption{The mean square deviation of the image from the ideal response as a function of field gradient strength. The lines correspond to different values of $N$ and particle textures. Panels (a), (b), and (c) refer to $\kappa = 1$, $3$, and $5$, respectively. The orange lines are parallel-textured multicores; blue lines are untextured multicores. The test distribution is that of Fig.~\ref{fig:NIPSFandConvolution}c. The black dashed line gives the Langevin result.}
    \label{fig:NIMSD}
\end{figure}

The double-peaked differential susceptibility translates directly into imaging performance. An ideal $\delta$-function PSF would in principle allow exact reconstruction. Typically, the resolution of a PSF is given by the full width at half maximum (FWHM) of a peak; however, with two peaks it is not clear that this is a meaningful measure. Instead, we compare the images produced by each tracer directly. We take a one-dimensional test distribution of tracer, $\rho(x)$, containing features of different shapes and widths, similar to that used in the original X-space MPI publication.\cite{Goodwill:2010} For a given gradient $G$, the PSF of each tracer is converted into a spatial kernel by evaluating $dm/d\xi$ at $\xi=kGx$, with $k=2.05\times10^{-3}~\mathrm{m\,A^{-1}}$. The image $s(x)$ is the convolution of $\rho(x)$ with this kernel, which is the signal an ideal X-space scanner would record. The kernels are normalised to unit sum, so that the image accounts only for broadening due to the particle architecture, not for any increase in intensity. Figure~\ref{fig:NIPSFandConvolution}c shows the resulting images for $N=10$, $\kappa=5$ and $\mu_{0}G=1~\mathrm{T\,m^{-1}}$. This gradient lies between those of human-scale scanners, $\sim0.2~\mathrm{T\,m^{-1}}$,\cite{Graeser:2019} and preclinical scanners, $\sim2$--$7~\mathrm{T\,m^{-1}}$,\cite{Goodwill:2012, Tay:2020} and gives features approximately $1~\mathrm{cm}$ wide. To quantify image accuracy, we compute the mean square deviation (MSD) between $s(x)$ and $\rho(x)$ as a function of $G$, Fig.~\ref{fig:NIMSD}. 

\begin{equation}\label{eqn:MSD}
    \mathrm{MSD}(G) = \frac{1}{(x_{\mathrm{max}}-x_{\mathrm{min}})}\int_{x_{\mathrm{min}}}^{x_{\mathrm{max}}}\,\big[s(x) - \rho(x)\big]^{2}dx.
\end{equation}

\noindent Here, $s(x)$ and $\rho(x)$ are the computed and ideal distributions, respectively. The results of Eq.~(\ref{eqn:MSD}) are shown in Fig.~\ref{fig:NIMSD}. For textured multicores, higher values of $N$ and $\kappa$ produce more accurate images; for untextured multicores the opposite is true. For example, a parallel-textured multicore with $\kappa=3$, $N=100$, at $\mu_{0}G=0.5~\mathrm{T\,m^{-1}}$ (orange curves in Fig.~\ref{fig:NIMSD}b) achieves an accuracy of about $\mathrm{MSD}=0.02$. To reach the same accuracy, the untextured counterpart requires approximately $\mu_{0}G=1.0~\mathrm{T\,m^{-1}}$ (blue curves in Fig.~\ref{fig:NIMSD}b), or approximately double the field gradient strength. This effect is enhanced by increasing $\kappa$, as can be seen by comparing Fig.~\ref{fig:NIMSD}a,c.

In harmonic-space MPI, a `system matrix' is measured by placing a point-like sample sequentially at each position of a volumetric grid, and the particle distribution is reconstructed through a matrix inversion.\cite{Rahmer:2009, Knopp:2017, Kluth:2018} Information about finer spatial detail is contained in the higher harmonics of the signal, so the key measure is how many harmonics are measurable above the background noise. In dynamic simulations at the field-free point ($\xi_0=10$, $f=25~\mathrm{kHz}$, $\kappa=5$), parallel-textured multicores show an increased response at all harmonics. Taking a detection threshold of $10^{-2}$ relative to the first harmonic, the Langevin response provides 5 measurable harmonics (excluding the first), untextured multicores 6 and parallel-textured multicores 8, independent of $N$ (Supplementary Note~2 and Supplementary Fig.~1).

\section{Discussion}

We have shown that magnetic texture, the shared orientation of the grain easy axes, is a design parameter that controls the nonlinear and dynamic magnetic response of multicore nanoparticles. Our statistical-mechanical theory agrees closely with Brownian dynamics simulations of non-interacting grains. In parallel-textured multicores, all grains share a single easy axis; this allows the multicore to align with the field and the grain moments to switch cooperatively along the shared axis. As a result, the magnetisation rises above the Langevin curve, increasingly so with $N$, and the differential susceptibility develops a distinctive double peak. Untextured multicores, in contrast, fall below the Langevin curve, as their randomly oriented easy axes cannot all follow the field; their residual order, and with it any benefit, decays as $\langle S\rangle\propto N^{-1/2}$.

In alternating fields, the Brownian rotation of a multicore is too slow to follow the field, and the response is set by the grains switching along their easy axes. Textured multicores give a tracer response peak about 1.7 times taller and 28\% narrower than untextured ones. The grain anisotropy has an optimum, as relaxation is governed by the N\'eel time of the grains rather than the hydrodynamic size of the particle. A larger $\kappa$ couples the grains more strongly to the texture, but it also lengthens the N\'eel relaxation time, which smears the response. The best balance lies between $\kappa = 3$ and $\kappa = 5$. The dominance of N\'eel relaxation over Brownian rotation is consistent with recent experiments on clustered SPIONs.\cite{Horno:2026}

Intergrain dipolar interactions reduce the magnetic response in all cases. For weak coupling, $\lambda=1$, the magnetisation is well described by a modified mean-field theory without fitting parameters, and textured multicores retain most of their advantage, including the optimal anisotropy between $\kappa=3$ and $\kappa=5$. For moderately strong coupling, $\lambda=3$, flux closure between grains dominates: tracer response peaks fall to or below the Langevin reference and broaden as $N$ increases, although for $\kappa=3$ and $\kappa=5$ textured multicores still outperform untextured ones.

These results translate into concrete guidelines for synthesis. First, the grains should have $\kappa$ between 3 and 5, corresponding to approximately 13--16~nm magnetite or 17--20~nm maghemite grains, with the caveat that shape and surface contributions to the effective anisotropy make these upper estimates. Second, the dynamic response is set by the N\'eel relaxation of the grains rather than by the Brownian rotation of the multicore, so coatings for cell targeting or biocompatibility, which increase the hydrodynamic size, will not slow the response. Third, intergrain interactions should be kept as low as possible, for example with silica spacers;\cite{Horno:2026} for 16~nm magnetite grains, a non-magnetic coating approximately 6.5~nm thick reduces the coupling to $\lambda\approx1$. Finally, our results offer a simple way of detecting texture experimentally through the static magnetic response. A textured sample shows an initial susceptibility of $\chi_0=1/3$, followed by a steep rise above the Langevin curve as $\xi$ increases.

For MPI, these properties make textured multicores promising tracers. In X-space MPI, parallel-textured multicores reach a given image accuracy at approximately half the field gradient of untextured ones, which is particularly relevant for human-scale scanners, where the gradient strength is a limiting factor. The mechanism resembles that of superferromagnetic chains,\cite{Tay:2021} but it is built into the particle and does not require any self-assembly in vivo.

An ideal parallel texture is a limiting case that will be hard to reproduce experimentally. Real multicores will also have polydisperse grains and, in fused nanoflowers, exchange coupling between grains, neither of which is included here, and the mean-field description of interactions holds only for weak coupling. The general expression for the magnetisation, Eq.~(\ref{eqn:MulticoreMagnetisation}), applies to any distribution of easy axes, so partially textured multicores can be treated within the same framework.

\section{Methods}\label{sec:Models}
\subsection{Equations of motion and Brownian dynamics}\label{sec:BD}

The magnetic moment of grain $i$ is $\vec{\mu}_{i}=\mu\vec{e}_{i}$, where $\vec{e}_{i}$ is a unit vector, and its easy axis is $\vec{n}_{i}$. The easy axes are fixed in the frame of the multicore and rotate with its angular velocity $\vec{\Omega}_{n}$, while each dipole moment rotates with its own angular velocity $\vec{\Omega}_{e,i}$, so that,

\begin{equation}
    \frac{d\vec{n}_{i}}{dt} = \vec{\Omega}_{n} \times \vec{n}_{i},
\end{equation}

\noindent
and

\begin{equation}
    \frac{d\vec{e}_{i}}{dt} = \vec{\Omega}_{e,i} \times \vec{e}_{i}.
\end{equation}

\noindent

The angular velocity of the magnetic multicore is given by,

\begin{equation}
    \vec{\Omega}_{n} = \Gamma_{n}^{-1}\vec{M}\times\vec{H} + \vec{\Omega}_{n}^{\mathrm{rand}},
\end{equation}

\noindent
where $\vec{M} = \sum_{i}\vec{\mu}_{i}$ is the total magnetic moment of the multicore. The anisotropy and dipolar torques between the grains are internal to the multicore and cancel, so only the external field rotates the multicore as a whole. The coefficient $\Gamma_{n}$ is the rotational friction coefficient of the multicore and gives the Brownian relaxation time of the multicore by $\tau_{\mathrm{B}}=\Gamma_{n}/2k_{\mathrm{B}}T$. It depends on both the hydrodynamic volume of the particle and the viscosity of the suspending fluid.

The angular velocity of the individual dipole moments is

\begin{equation}
    \vec{\Omega}_{e,i}-\vec{\Omega}_{n} = \Gamma_{e}^{-1}\vec{\mu}_{i}\times(\vec{H}+\vec{H}_{\mathrm{A},i}+\vec{H}_{\mathrm{d},i})+ \vec{\Omega}_{e,i}^{\mathrm{rand}}.
\end{equation}

\noindent
The coefficient $\Gamma_{e}$ is related to the Debye relaxation time of a dipole, $\tau_{\mathrm{D}}=\Gamma_{e}/2k_{\mathrm{B}}T$. $\vec{H}_{\mathrm{A},i}$ is the anisotropy field, which couples the dipole moment to its easy axis

\begin{equation}
    \vec{H}_{\mathrm{A},i} = \frac{2\kappa k_{\mathrm{B}}T}{\mu}(\vec{e}_{i}\cdot\vec{n}_{i})\vec{n}_{i}.
\end{equation}

\noindent
$\vec{H}_{\mathrm{d},i}$ is the dipolar field felt by the dipole from interactions with the other grains. In non-interacting systems $\vec{H}_{\mathrm{d},i}=0$.

The two quantities $\tau_{\mathrm{B}}$ and $\tau_{\mathrm{D}}$ define the two timescales for our simulations. In the static simulations we have chosen $\tau_{\mathrm{B}}/\tau_{\mathrm{D}} = 200$, while in the dynamic simulations $\tau_{\mathrm{B}}$ is scaled with the size of the multicore (see \textit{Dynamic simulations and tracer response}). Accordingly, magnetic relaxation in multicores with many grains is dominated by the N\'eel relaxation of the individual grains. In reality the ratio between $\tau_{\mathrm{B}}$ and $\tau_{\mathrm{D}}$ can be much larger, but the difference is such that the two timescales are effectively decoupled and, in equilibrium simulations, using a smaller ratio does not affect the results and serves to speed up Brownian dynamics. In the case of non-equilibrium AC field simulations the choice of $\tau_{\mathrm{B}}$ can matter, particularly if $1/\tau_{\mathrm{B}}$ is similar to the field frequency.

Brownian dynamics simulations were performed in ESPResSo\cite{Weeber2024} using its implementation of the egg model\cite{Pyanzina:2025}. The random thermal noise of the multicore and the dipoles satisfy their respective fluctuation dissipation theorems,

\begin{equation}
    \langle\Omega_{n,\alpha}^{\mathrm{rand}}(t)\,\Omega_{n,\beta}^{\mathrm{rand}}(t')\rangle = \frac{1}{\tau_{\mathrm{B}}} \delta_{\alpha\beta}\delta(t-t'),
\end{equation}

\begin{equation}
    \langle\Omega_{e,i\alpha}^{\mathrm{rand}}(t)\,\Omega_{e,j\beta}^{\mathrm{rand}}(t')\rangle = \frac{1}{\tau_{\mathrm{D}}} \delta_{ij}\delta_{\alpha\beta}\delta(t-t'),
\end{equation}

\noindent
where $\alpha$ and $\beta$ denote the Cartesian components.

The simulation parameters are as follows. Simulations were performed between $\xi=0$ and $\xi=10$ in increments of $\Delta\xi = 0.2$. At each value of $\xi$ the simulation is equilibrated for $t=\tau_{\mathrm{B}} = 200\tau_{\mathrm{D}}$, before a production run of $t = 5\tau_{\mathrm{B}}$. The temperature is set to $T^{*}=1.0$ and the lengthscale is defined as $\sigma=d$. The timestep is $\delta t = 0.001\tau_{\mathrm{D}}$. Each point is calculated over an average of at least 20 independent simulations and in some cases up to 160 to improve the statistics of multicores containing fewer grains.

\subsection{Intergrain dipolar interactions}\label{sec:interactions}

In simulations, the intergrain interactions are modelled with the well-known point-dipole potential,

\begin{equation}
    U_{\mathrm{dip}} = \frac{\mu_0}{4\pi}\left[\frac{(\vec{\mu}_{i}\cdot\vec{\mu}_{j})}{r_{ij}^3} - \frac{3(\vec{\mu}_{i}\cdot \vec{r}_{ij})(\vec{\mu}_{j}\cdot \vec{r}_{ij})}{r_{ij}^5}\right].
\end{equation}

\noindent
In this equation $\mu_0$ is the vacuum permeability, $\vec{\mu}_i$ and $\vec{\mu}_j$ are the dipole vectors, and $\vec{r}_{ij}$ is the separation vector between the two dipoles. The current work focuses on monodisperse grains that all have the same magnetic moment $\mu$. The strength of the interactions is characterised by the dipolar coupling parameter
\begin{equation}
    \lambda = \frac{\mu_0}{4\pi}\frac{\mu^2}{k_{\mathrm{B}}T d^3}.
\end{equation}

\noindent
This is the characteristic dipolar energy of two touching grains relative to the thermal energy; two touching grains in a head-to-tail arrangement have an energy of $-2\lambda k_{\mathrm{B}}T$. In the case of weak interactions, the magnetisation curve can be approximated with a modified mean-field theory,\cite{Ivanov:2001} which accounts for the demagnetising field produced by the surrounding grains. This theory assumes that every grain feels the same field. In reality this is not the case, as surface grains feel a smaller field than those in the centre, and this is a drawback of the method for multicores. For multicores there is also a choice to be made regarding the grain volume fraction. The multicores are constructed with the grain \textit{centres} inside a sphere of diameter $D$. In reality the grains themselves extend up to $d/2$ beyond this sphere, reducing the effective volume fraction. We, therefore, use an effective volume fraction of $\varphi_{\mathrm{eff}} = N d^{3}/(D + d)^{3}$.\cite{Elfimova:2019} Throughout, the multicores themselves are taken to be infinitely dilute and so $\lambda$ describes only the interactions between grains within a single multicore. Interactions between multicores are neglected.

\subsection{Dynamic simulations and tracer response}\label{sec:DynamicMethods}

Dynamic simulations were performed using the same model in an oscillating field with a uniform, constant bias, $\xi(t) = \xi_{\mathrm{b}} + \xi_{0}\cos(2\pi f t)$, applied along the $z$-axis. The amplitude of the oscillating field was set to $\xi_{0}=10$. The bias field was held constant in each simulation and varied between $\xi_{\mathrm{b}}=0$ and $\xi_{\mathrm{b}}=20$ in increments of $\Delta\xi_{\mathrm{b}}=1$. Negative bias fields were not simulated, as the response at $-\xi_{\mathrm{b}}$ is equivalent to that at $\xi_{\mathrm{b}}$ with the scan direction reversed. The field frequency was set to $f = 1.75\times10^{-3}\,\tau_{\mathrm{D}}^{-1}$, which corresponds to $f=25~\mathrm{kHz}$ with $\tau_{\mathrm{D}} = 7\times10^{-8}~\mathrm{s}$. In the static simulations $\tau_{\mathrm{B}}/\tau_{\mathrm{D}}$ only affects the rate of equilibration, but in an AC field the rotation of the multicore could be important. The Brownian relaxation time was, therefore, scaled with the volume of the multicore, $\tau_{\mathrm{B}} = 100N\tau_{\mathrm{D}}$, giving $2\pi f\tau_{\mathrm{B}} = 5.5$, $11$, and $55$ for $N=5$, $10$, and $50$, respectively. The timestep was $\delta t = 0.001\tau_{\mathrm{D}}$.

Multicores were initialised in a random orientation and equilibrated in the oscillating field for approximately $2\tau_{\mathrm{B}}$ before a production run of 10 field periods. Where relevant, dipole-dipole interactions between grains were calculated by direct summation with open boundary conditions to avoid self-interaction of the multicore. The dipole moment was set to $\mu=\sqrt{\lambda}$ and the field scaled by $1/\mu$ to keep $\xi$ constant. Results were averaged over between 24 and 120 independent simulations. More simulations were required for multicores with fewer grains as their response is noisier.

The tracer response was calculated following the method of Garraud et al.\cite{Garraud:2018} The averaged magnetisation $M_{z}(t)$ was reconstructed from its Fourier components at integer harmonics of the field frequency up to $h=25$, to filter out high-frequency noise. The tracer response, $\mathrm{TR}=(\partial M/\partial t)/(\partial\xi/\partial t)$, was then calculated over a single field cycle. The points with the smallest 50\% of $|\partial\xi/\partial t|$ were discarded, as the TR is noisy where the field changes slowly (velocity compensation). The remaining points from all bias fields were ordered by $\xi$ and divided into 250 bins for the positive and negative scans separately (position compensation). Here, we take the average TR in each bin, as opposed to the maximum used by Garraud et al., which biases the TR towards larger values.

\subsection{Mapping to physical units}\label{sec:units}

To give some context to the simulations, we calculate some real quantities from the parameters simulated in this paper. Taking the bulk anisotropy of magnetite, $K\approx10^{4}~\mathrm{J\,m^{-3}}$, at $T=298~\mathrm{K}$ we can calculate the grain volume for a given value of $\kappa$ from $\kappa = KV_{\mathrm{grain}}/k_{\mathrm{B}}T$. The values $\kappa=1$, $3$ and $5$ correspond to grain diameters of approximately $9$, $13$ and $16~\mathrm{nm}$. For maghemite, $K\approx4.7\times10^{3}~\mathrm{J\,m^{-3}}$, the corresponding diameters are approximately $12$, $17$ and $20~\mathrm{nm}$. The effective anisotropy of nanoparticles is often larger than the bulk value because of shape and surface contributions, so these diameters should be regarded as upper estimates. Choosing $\kappa=5$, and $N=50$ the diameter of the total multicore is $ D = (6NV_{\mathrm{grain}}/\pi\varphi)^{1/3} \simeq 100~\mathrm{nm}$. The saturation magnetisation of magnetite is approximately $M_{\mathrm{s}}=480\times10^{3}~\mathrm{Am}^{-1}$. Therefore the dipole moment of a grain is $\mu_{\mathrm{grain}} = M_{\mathrm{s}}V_{\mathrm{grain}} = 10^{-18}~\mathrm{Am}^{2}$. Finally, we calculate the Brownian and N\'eel relaxation times in water with viscosity $\eta = 10^{-3}~\mathrm{Pa~s}$. Brownian rotation, $\tau_{\mathrm{B}} = \pi\eta D^{3}/2k_{\mathrm{B}}T = 3.82\times10^{-4}~\mathrm{s} = 382~\mu\mathrm{s}$. The N\'eel relaxation time can be roughly estimated as $\tau_{\mathrm{N\acute{e}el}} = \tau_{0} \exp(\kappa) = 1.5\times10^{-8}$--$1.5\times10^{-7}~\mathrm{s}$, with an attempt time $\tau_{0}$ between $10^{-10}$ and $10^{-9}~\mathrm{s}$. The AC field in the dynamic simulations maps roughly onto a field with amplitude $40~\mathrm{mT}$ and frequency $f=25~\mathrm{kHz}$, and was chosen to ensure adequate coverage of the nonlinear parts of the magnetisation curve in simulations.

\section{Data availability}
The data underlying this study are openly available in Zenodo at 10.5281/zenodo.24827227.

\section{Code availability}
Simulations were performed with ESPResSo,\cite{Weeber2024} which is open source. Simulation and analysis scripts are available in the Zenodo record above.

\section{Acknowledgements}
\sloppy
J.C. and S.K. are grateful for the support of the Austrian Science Fund (FWF) [10.55776/PAT4120124, available via \url{https://www.fwf.ac.at/en/discover/research-radar}]. D.M. was funded by the Austrian Science Fund (FWF) 10.55776/J4915. A.A.K. acknowledges financial support by the Austrian Science Fund (FWF) [10.55776/PAT4307624].

\section{Author contributions}
\ J.G.C.\ performed the simulations and analysis, and wrote the manuscript; J.G.C.\ and A.A.K.\ developed the theory; D.M. developed the software; all authors discussed the results and reviewed  the manuscript.

\section{Competing interests}
The authors declare no competing interests.

\bibliographystyle{naturemag}
\bibliography{MPI}

\begin{thebibliography}{10}
\expandafter\ifx\csname url\endcsname\relax
  \def\url#1{\texttt{#1}}\fi
\expandafter\ifx\csname urlprefix\endcsname\relax\def\urlprefix{URL }\fi
\providecommand{\bibinfo}[2]{#2}
\providecommand{\eprint}[2][]{\url{#2}}

\bibitem{Gutierrez:2015}
\bibinfo{author}{Guti\'{e}rrez, L.} \emph{et~al.}
\newblock \bibinfo{title}{Synthesis methods to prepare single- and multi-core iron oxide nanoparticles for biomedical applications}.
\newblock \emph{\bibinfo{journal}{Dalton Transactions}} \textbf{\bibinfo{volume}{44}}, \bibinfo{pages}{2943--2952} (\bibinfo{year}{2015}).

\bibitem{Bender:2017}
\bibinfo{author}{Bender, P.} \emph{et~al.}
\newblock \bibinfo{title}{Structural and magnetic properties of multi-core nanoparticles analysed using a generalised numerical inversion method}.
\newblock \emph{\bibinfo{journal}{Scientific Reports}} \textbf{\bibinfo{volume}{7}}, \bibinfo{pages}{45990} (\bibinfo{year}{2017}).

\bibitem{Eberbeck:2013}
\bibinfo{author}{Eberbeck, D.} \emph{et~al.}
\newblock \bibinfo{title}{Multicore magnetic nanoparticles for magnetic particle imaging}.
\newblock \emph{\bibinfo{journal}{IEEE Transactions on Magnetics}} \textbf{\bibinfo{volume}{49}}, \bibinfo{pages}{269--274} (\bibinfo{year}{2013}).

\bibitem{Ludwig:2014}
\bibinfo{author}{Ludwig, F.} \emph{et~al.}
\newblock \bibinfo{title}{Self-consistent magnetic properties of magnetite tracers optimized for magnetic particle imaging measured by ac susceptometry, magnetorelaxometry and magnetic particle spectroscopy}.
\newblock \emph{\bibinfo{journal}{Journal of Magnetism and Magnetic Materials}} \textbf{\bibinfo{volume}{360}}, \bibinfo{pages}{169--173} (\bibinfo{year}{2014}).

\bibitem{Lartigue:2012}
\bibinfo{author}{Lartigue, L.} \emph{et~al.}
\newblock \bibinfo{title}{Cooperative organization in iron oxide multi-core nanoparticles potentiates their efficiency as heating mediators and {MRI} contrast agents}.
\newblock \emph{\bibinfo{journal}{ACS Nano}} \textbf{\bibinfo{volume}{6}}, \bibinfo{pages}{10935--10949} (\bibinfo{year}{2012}).

\bibitem{Hugounenq:2012}
\bibinfo{author}{Hugounenq, P.} \emph{et~al.}
\newblock \bibinfo{title}{Iron oxide monocrystalline nanoflowers for highly efficient magnetic hyperthermia}.
\newblock \emph{\bibinfo{journal}{The Journal of Physical Chemistry C}} \textbf{\bibinfo{volume}{116}}, \bibinfo{pages}{15702--15712} (\bibinfo{year}{2012}).

\bibitem{EgeaBenavente:2023}
\bibinfo{author}{Egea-Benavente, D.} \emph{et~al.}
\newblock \bibinfo{title}{Cubic mesocrystal magnetic iron oxide nanoparticle formation by oriented aggregation of cubes in organic media: A rational design to enhance the magnetic hyperthermia efficiency}.
\newblock \emph{\bibinfo{journal}{ACS Applied Materials \& Interfaces}} \textbf{\bibinfo{volume}{15}}, \bibinfo{pages}{32162--32176} (\bibinfo{year}{2023}).

\bibitem{Kralj:2015}
\bibinfo{author}{Kralj, S.} \& \bibinfo{author}{Makovec, D.}
\newblock \bibinfo{title}{Magnetic assembly of superparamagnetic iron oxide nanoparticle clusters into nanochains and nanobundles}.
\newblock \emph{\bibinfo{journal}{ACS Nano}} \textbf{\bibinfo{volume}{9}}, \bibinfo{pages}{9700--9707} (\bibinfo{year}{2015}).

\bibitem{Bender:2018}
\bibinfo{author}{Bender, P.} \emph{et~al.}
\newblock \bibinfo{title}{Relating magnetic properties and high hyperthermia performance of iron oxide nanoflowers}.
\newblock \emph{\bibinfo{journal}{The Journal of Physical Chemistry C}} \textbf{\bibinfo{volume}{122}}, \bibinfo{pages}{3068--3077} (\bibinfo{year}{2018}).

\bibitem{Kuznetsov:2023}
\bibinfo{author}{Kuznetsov, A.~A.}, \bibinfo{author}{Novak, E.~V.}, \bibinfo{author}{Pyanzina, E.~S.} \& \bibinfo{author}{Kantorovich, S.~S.}
\newblock \bibinfo{title}{Multicore-based ferrofluids in zero field: initial magnetic susceptibility and self-assembly mechanisms}.
\newblock \emph{\bibinfo{journal}{Soft Matter}} \textbf{\bibinfo{volume}{19}}, \bibinfo{pages}{4549--4561} (\bibinfo{year}{2023}).

\bibitem{Pyanzina:2025}
\bibinfo{author}{Pyanzina, E.~S.}, \bibinfo{author}{Novak, E.~V.}, \bibinfo{author}{Kuznetsov, A.~A.} \& \bibinfo{author}{Kantorovich, S.~S.}
\newblock \bibinfo{title}{Dynamic magnetic response of multicore particles: The role of grain magnetic anisotropy and intergrain interactions}.
\newblock \emph{\bibinfo{journal}{Journal of Molecular Liquids}} \textbf{\bibinfo{volume}{421}}, \bibinfo{pages}{126842} (\bibinfo{year}{2025}).

\bibitem{Zverev:2026}
\bibinfo{author}{Zverev, V.}, \bibinfo{author}{Novak, E.}, \bibinfo{author}{Kuznetsov, A.~A.} \& \bibinfo{author}{Kantorovich, S.}
\newblock \bibinfo{title}{Dynamic magnetic response of magnetic multicore particles: Competing anisotropies}.
\newblock \emph{\bibinfo{journal}{Physical Review E}} \textbf{\bibinfo{volume}{114}}, \bibinfo{pages}{045405} (\bibinfo{year}{2026}).

\bibitem{Gleich:2005}
\bibinfo{author}{Gleich, B.} \& \bibinfo{author}{Weizenecker, J.}
\newblock \bibinfo{title}{Tomographic imaging using the nonlinear response of magnetic particles}.
\newblock \emph{\bibinfo{journal}{Nature}} \textbf{\bibinfo{volume}{435}}, \bibinfo{pages}{1214--1217} (\bibinfo{year}{2005}).

\bibitem{Weizenecker:2009}
\bibinfo{author}{Weizenecker, J.}, \bibinfo{author}{Gleich, B.}, \bibinfo{author}{Rahmer, J.}, \bibinfo{author}{Dahnke, H.} \& \bibinfo{author}{Borgert, J.}
\newblock \bibinfo{title}{Three-dimensional real-time \textit{in vivo} magnetic particle imaging}.
\newblock \emph{\bibinfo{journal}{Physics in Medicine and Biology}} \textbf{\bibinfo{volume}{54}}, \bibinfo{pages}{L1--L10} (\bibinfo{year}{2009}).

\bibitem{Saritas:2013}
\bibinfo{author}{Saritas, E.~U.} \emph{et~al.}
\newblock \bibinfo{title}{Magnetic particle imaging ({MPI}) for {NMR} and {MRI} researchers}.
\newblock \emph{\bibinfo{journal}{Journal of Magnetic Resonance}} \textbf{\bibinfo{volume}{229}}, \bibinfo{pages}{116--126} (\bibinfo{year}{2013}).

\bibitem{Knopp:2017}
\bibinfo{author}{Knopp, T.}, \bibinfo{author}{Gdaniec, N.} \& \bibinfo{author}{M\"{o}ddel, M.}
\newblock \bibinfo{title}{Magnetic particle imaging: from proof of principle to preclinical applications}.
\newblock \emph{\bibinfo{journal}{Physics in Medicine \& Biology}} \textbf{\bibinfo{volume}{62}}, \bibinfo{pages}{R124--R178} (\bibinfo{year}{2017}).

\bibitem{Goodwill:2012}
\bibinfo{author}{Goodwill, P.~W.} \emph{et~al.}
\newblock \bibinfo{title}{{X}-space {MPI}: Magnetic nanoparticles for safe medical imaging}.
\newblock \emph{\bibinfo{journal}{Advanced Materials}} \textbf{\bibinfo{volume}{24}}, \bibinfo{pages}{3870--3877} (\bibinfo{year}{2012}).

\bibitem{Lu:2013}
\bibinfo{author}{Lu, K.}, \bibinfo{author}{Goodwill, P.~W.}, \bibinfo{author}{Saritas, E.~U.}, \bibinfo{author}{Zheng, B.} \& \bibinfo{author}{Conolly, S.~M.}
\newblock \bibinfo{title}{Linearity and shift invariance for quantitative magnetic particle imaging}.
\newblock \emph{\bibinfo{journal}{IEEE Transactions on Medical Imaging}} \textbf{\bibinfo{volume}{32}}, \bibinfo{pages}{1565--1575} (\bibinfo{year}{2013}).

\bibitem{Zheng:2016}
\bibinfo{author}{Zheng, B.} \emph{et~al.}
\newblock \bibinfo{title}{Quantitative magnetic particle imaging monitors the transplantation, biodistribution, and clearance of stem cells \textit{in vivo}}.
\newblock \emph{\bibinfo{journal}{Theranostics}} \textbf{\bibinfo{volume}{6}}, \bibinfo{pages}{291--301} (\bibinfo{year}{2016}).

\bibitem{Sehl:2021}
\bibinfo{author}{Sehl, O.~C.} \& \bibinfo{author}{Foster, P.~J.}
\newblock \bibinfo{title}{The sensitivity of magnetic particle imaging and fluorine-19 magnetic resonance imaging for cell tracking}.
\newblock \emph{\bibinfo{journal}{Scientific Reports}} \textbf{\bibinfo{volume}{11}}, \bibinfo{pages}{22198} (\bibinfo{year}{2021}).

\bibitem{Yu:2017}
\bibinfo{author}{Yu, E.~Y.} \emph{et~al.}
\newblock \bibinfo{title}{Magnetic particle imaging: A novel \textit{in vivo} imaging platform for cancer detection}.
\newblock \emph{\bibinfo{journal}{Nano Letters}} \textbf{\bibinfo{volume}{17}}, \bibinfo{pages}{1648--1654} (\bibinfo{year}{2017}).

\bibitem{Orendorff:2017}
\bibinfo{author}{Orendorff, R.} \emph{et~al.}
\newblock \bibinfo{title}{First \textit{in vivo} traumatic brain injury imaging via magnetic particle imaging}.
\newblock \emph{\bibinfo{journal}{Physics in Medicine \& Biology}} \textbf{\bibinfo{volume}{62}}, \bibinfo{pages}{3501--3509} (\bibinfo{year}{2017}).

\bibitem{Tay:2018}
\bibinfo{author}{Tay, Z.~W.} \emph{et~al.}
\newblock \bibinfo{title}{Magnetic particle imaging-guided heating \textit{in vivo} using gradient fields for arbitrary localization of magnetic hyperthermia therapy}.
\newblock \emph{\bibinfo{journal}{ACS Nano}} \textbf{\bibinfo{volume}{12}}, \bibinfo{pages}{3699--3713} (\bibinfo{year}{2018}).

\bibitem{Panagiotopoulos:2015}
\bibinfo{author}{Panagiotopoulos, N.} \emph{et~al.}
\newblock \bibinfo{title}{Magnetic particle imaging: current developments and future directions}.
\newblock \emph{\bibinfo{journal}{International Journal of Nanomedicine}} \textbf{\bibinfo{volume}{10}}, \bibinfo{pages}{3097--3114} (\bibinfo{year}{2015}).

\bibitem{HarvellSmith:2022}
\bibinfo{author}{Harvell-Smith, S.}, \bibinfo{author}{Tung, L.~D.} \& \bibinfo{author}{Thanh, N. T.~K.}
\newblock \bibinfo{title}{Magnetic particle imaging: tracer development and the biomedical applications of a radiation-free, sensitive, and quantitative imaging modality}.
\newblock \emph{\bibinfo{journal}{Nanoscale}} \textbf{\bibinfo{volume}{14}}, \bibinfo{pages}{3658--3697} (\bibinfo{year}{2022}).

\bibitem{Brenner:2007}
\bibinfo{author}{Brenner, D.~J.} \& \bibinfo{author}{Hall, E.~J.}
\newblock \bibinfo{title}{Computed tomography --- an increasing source of radiation exposure}.
\newblock \emph{\bibinfo{journal}{New England Journal of Medicine}} \textbf{\bibinfo{volume}{357}}, \bibinfo{pages}{2277--2284} (\bibinfo{year}{2007}).

\bibitem{SmithBindman:2025}
\bibinfo{author}{Smith-Bindman, R.} \emph{et~al.}
\newblock \bibinfo{title}{Projected lifetime cancer risks from current computed tomography imaging}.
\newblock \emph{\bibinfo{journal}{JAMA Internal Medicine}} \textbf{\bibinfo{volume}{185}}, \bibinfo{pages}{710--719} (\bibinfo{year}{2025}).

\bibitem{Goodwill:2010}
\bibinfo{author}{Goodwill, P.~W.} \& \bibinfo{author}{Conolly, S.~M.}
\newblock \bibinfo{title}{The x-space formulation of the magnetic particle imaging process: 1-d signal, resolution, bandwidth, snr, sar, and magnetostimulation}.
\newblock \emph{\bibinfo{journal}{IEEE Transactions on Medical Imaging}} \textbf{\bibinfo{volume}{29}}, \bibinfo{pages}{1851--1859} (\bibinfo{year}{2010}).

\bibitem{Graeser:2019}
\bibinfo{author}{Graeser, M.} \emph{et~al.}
\newblock \bibinfo{title}{Human-sized magnetic particle imaging for brain applications}.
\newblock \emph{\bibinfo{journal}{Nature Communications}} \textbf{\bibinfo{volume}{10}}, \bibinfo{pages}{1936} (\bibinfo{year}{2019}).

\bibitem{Vogel:2023}
\bibinfo{author}{Vogel, P.} \emph{et~al.}
\newblock \bibinfo{title}{{iMPI}: portable human-sized magnetic particle imaging scanner for real-time endovascular interventions}.
\newblock \emph{\bibinfo{journal}{Scientific Reports}} \textbf{\bibinfo{volume}{13}}, \bibinfo{pages}{10472} (\bibinfo{year}{2023}).

\bibitem{Mason:2026}
\bibinfo{author}{Mason, E.} \emph{et~al.}
\newblock \bibinfo{title}{Magnetic particle imaging in human subjects}.
\newblock \bibinfo{howpublished}{Research Square preprint} (\bibinfo{year}{2026}).
\newblock \bibinfo{note}{DOI: 10.21203/rs.3.rs-8825005/v1}.

\bibitem{Tay:2021}
\bibinfo{author}{Tay, Z.~W.} \emph{et~al.}
\newblock \bibinfo{title}{Superferromagnetic nanoparticles enable order-of-magnitude resolution \& sensitivity gain in magnetic particle imaging}.
\newblock \emph{\bibinfo{journal}{Small Methods}} \textbf{\bibinfo{volume}{5}}, \bibinfo{pages}{2100796} (\bibinfo{year}{2021}).

\bibitem{VelazquezAlbino:2025}
\bibinfo{author}{Velazquez-Albino, A.~C.}, \bibinfo{author}{Imhoff, E.~D.} \& \bibinfo{author}{Rinaldi-Ramos, C.~M.}
\newblock \bibinfo{title}{Advances in engineering nanoparticles for magnetic particle imaging ({MPI})}.
\newblock \emph{\bibinfo{journal}{Science Advances}} \textbf{\bibinfo{volume}{11}}, \bibinfo{pages}{eado7356} (\bibinfo{year}{2025}).

\bibitem{Ferguson:2015}
\bibinfo{author}{Ferguson, R.~M.} \emph{et~al.}
\newblock \bibinfo{title}{Magnetic particle imaging with tailored iron oxide nanoparticle tracers}.
\newblock \emph{\bibinfo{journal}{IEEE Transactions on Medical Imaging}} \textbf{\bibinfo{volume}{34}}, \bibinfo{pages}{1077--1084} (\bibinfo{year}{2015}).

\bibitem{Ferguson:2011}
\bibinfo{author}{Ferguson, R.~M.}, \bibinfo{author}{Minard, K.~R.}, \bibinfo{author}{Khandhar, A.~P.} \& \bibinfo{author}{Krishnan, K.~M.}
\newblock \bibinfo{title}{Optimizing magnetite nanoparticles for mass sensitivity in magnetic particle imaging}.
\newblock \emph{\bibinfo{journal}{Medical Physics}} \textbf{\bibinfo{volume}{38}}, \bibinfo{pages}{1619--1626} (\bibinfo{year}{2011}).

\bibitem{Shasha:2019}
\bibinfo{author}{Shasha, C.}, \bibinfo{author}{Teeman, E.} \& \bibinfo{author}{Krishnan, K.~M.}
\newblock \bibinfo{title}{Nanoparticle core size optimization for magnetic particle imaging}.
\newblock \emph{\bibinfo{journal}{Biomedical Physics \& Engineering Express}} \textbf{\bibinfo{volume}{5}}, \bibinfo{pages}{055010} (\bibinfo{year}{2019}).

\bibitem{Croft:2012}
\bibinfo{author}{Croft, L.~R.}, \bibinfo{author}{Goodwill, P.~W.} \& \bibinfo{author}{Conolly, S.~M.}
\newblock \bibinfo{title}{Relaxation in {X}-space magnetic particle imaging}.
\newblock \emph{\bibinfo{journal}{IEEE Transactions on Medical Imaging}} \textbf{\bibinfo{volume}{31}}, \bibinfo{pages}{2335--2342} (\bibinfo{year}{2012}).

\bibitem{Deissler:2014}
\bibinfo{author}{Deissler, R.~J.}, \bibinfo{author}{Wu, Y.} \& \bibinfo{author}{Martens, M.~A.}
\newblock \bibinfo{title}{Dependence of {Brownian} and {N\'{e}el} relaxation times on magnetic field strength}.
\newblock \emph{\bibinfo{journal}{Medical Physics}} \textbf{\bibinfo{volume}{41}}, \bibinfo{pages}{012301} (\bibinfo{year}{2014}).

\bibitem{Tay:2017}
\bibinfo{author}{Tay, Z.~W.}, \bibinfo{author}{Hensley, D.~W.}, \bibinfo{author}{Vreeland, E.~C.}, \bibinfo{author}{Zheng, B.} \& \bibinfo{author}{Conolly, S.~M.}
\newblock \bibinfo{title}{The relaxation wall: experimental limits to improving {MPI} spatial resolution by increasing nanoparticle core size}.
\newblock \emph{\bibinfo{journal}{Biomedical Physics \& Engineering Express}} \textbf{\bibinfo{volume}{3}}, \bibinfo{pages}{035003} (\bibinfo{year}{2017}).

\bibitem{Vogel:2021}
\bibinfo{author}{Vogel, P.} \emph{et~al.}
\newblock \bibinfo{title}{Synomag{\textregistered}: The new high-performance tracer for magnetic particle imaging}.
\newblock \emph{\bibinfo{journal}{International Journal on Magnetic Particle Imaging}} \textbf{\bibinfo{volume}{7}}, \bibinfo{pages}{2103003} (\bibinfo{year}{2021}).

\bibitem{Estelrich:2015}
\bibinfo{author}{Estelrich, J.}, \bibinfo{author}{Escribano, E.}, \bibinfo{author}{Queralt, J.} \& \bibinfo{author}{Busquets, M.}
\newblock \bibinfo{title}{Iron oxide nanoparticles for magnetically-guided and magnetically-responsive drug delivery}.
\newblock \emph{\bibinfo{journal}{International Journal of Molecular Sciences}} \textbf{\bibinfo{volume}{16}}, \bibinfo{pages}{8070--8101} (\bibinfo{year}{2015}).

\bibitem{Khandhar:2017}
\bibinfo{author}{Khandhar, A.~P.} \emph{et~al.}
\newblock \bibinfo{title}{Evaluation of {PEG}-coated iron oxide nanoparticles as blood pool tracers for preclinical magnetic particle imaging}.
\newblock \emph{\bibinfo{journal}{Nanoscale}} \textbf{\bibinfo{volume}{9}}, \bibinfo{pages}{1299--1306} (\bibinfo{year}{2017}).

\bibitem{RiveraRodriguez:2021}
\bibinfo{author}{Rivera-Rodriguez, A.} \emph{et~al.}
\newblock \bibinfo{title}{Tracking adoptive {T cell} immunotherapy using magnetic particle imaging}.
\newblock \emph{\bibinfo{journal}{Nanotheranostics}} \textbf{\bibinfo{volume}{5}}, \bibinfo{pages}{431--444} (\bibinfo{year}{2021}).

\bibitem{Zhao:2020}
\bibinfo{author}{Zhao, Z.} \& \bibinfo{author}{Rinaldi, C.}
\newblock \bibinfo{title}{Computational predictions of enhanced magnetic particle imaging performance by magnetic nanoparticle chains}.
\newblock \emph{\bibinfo{journal}{Physics in Medicine \& Biology}} \textbf{\bibinfo{volume}{65}}, \bibinfo{pages}{185013} (\bibinfo{year}{2020}).

\bibitem{Schoenen:2025}
\bibinfo{author}{Schoenen, M.} \emph{et~al.}
\newblock \bibinfo{title}{Linear magnetic nanoparticle structures as key feature in magnetic particle imaging}.
\newblock \emph{\bibinfo{journal}{Physics in Medicine \& Biology}} \textbf{\bibinfo{volume}{70}}, \bibinfo{pages}{195002} (\bibinfo{year}{2025}).

\bibitem{Garlepp:2026}
\bibinfo{author}{Garlepp, J.}
\newblock \emph{\bibinfo{title}{Multicore Superferromagnetic Iron Oxide Nanoparticles for High Resolution Magnetic Particle Imaging in Aqueous Media}}.
\newblock Master's thesis, \bibinfo{school}{EECS Department, University of California, Berkeley} (\bibinfo{year}{2026}).
\newblock \urlprefix\url{http://www2.eecs.berkeley.edu/Pubs/TechRpts/2026/EECS-2026-218.html}.

\bibitem{Maier:1958}
\bibinfo{author}{Maier, W.} \& \bibinfo{author}{Saupe, A.}
\newblock \bibinfo{title}{Eine einfache molekulare {Theorie} des nematischen kristallinfl{\"u}ssigen {Zustandes}}.
\newblock \emph{\bibinfo{journal}{Zeitschrift f{\"u}r Naturforschung A}} \textbf{\bibinfo{volume}{13}}, \bibinfo{pages}{564--566} (\bibinfo{year}{1958}).

\bibitem{Maier:1959}
\bibinfo{author}{Maier, W.} \& \bibinfo{author}{Saupe, A.}
\newblock \bibinfo{title}{Eine einfache molekular-statistische {Theorie} der nematischen kristallinfl{\"u}ssigen {Phase}. {Teil I}}.
\newblock \emph{\bibinfo{journal}{Zeitschrift f{\"u}r Naturforschung A}} \textbf{\bibinfo{volume}{14}}, \bibinfo{pages}{882--889} (\bibinfo{year}{1959}).

\bibitem{Shliomis:1993}
\bibinfo{author}{Shliomis, M.~I.} \& \bibinfo{author}{Stepanov, V.~I.}
\newblock \bibinfo{title}{Rotational viscosity of magnetic fluids: contribution of the brownian and n\'{e}el relaxational processes}.
\newblock \emph{\bibinfo{journal}{Journal of Magnetism and Magnetic Materials}} \textbf{\bibinfo{volume}{122}}, \bibinfo{pages}{196--199} (\bibinfo{year}{1993}).

\bibitem{Garraud:2018}
\bibinfo{author}{Garraud, N.} \emph{et~al.}
\newblock \bibinfo{title}{Benchtop magnetic particle relaxometer for detection, characterization and analysis of magnetic nanoparticles}.
\newblock \emph{\bibinfo{journal}{Physics in Medicine \& Biology}} \textbf{\bibinfo{volume}{63}}, \bibinfo{pages}{175016} (\bibinfo{year}{2018}).

\bibitem{Them:2017}
\bibinfo{author}{Them, K.}
\newblock \bibinfo{title}{On magnetic dipole--dipole interactions of nanoparticles in magnetic particle imaging}.
\newblock \emph{\bibinfo{journal}{Physics in Medicine \& Biology}} \textbf{\bibinfo{volume}{62}}, \bibinfo{pages}{5623--5639} (\bibinfo{year}{2017}).

\bibitem{Moor:2022}
\bibinfo{author}{Moor, L.} \emph{et~al.}
\newblock \bibinfo{title}{Particle interactions and their effect on magnetic particle spectroscopy and imaging}.
\newblock \emph{\bibinfo{journal}{Nanoscale}} \textbf{\bibinfo{volume}{14}}, \bibinfo{pages}{7163--7173} (\bibinfo{year}{2022}).

\bibitem{Horno:2026}
\bibinfo{author}{Horno, E.~U.} \emph{et~al.}
\newblock \bibinfo{title}{Tailoring inter-core distance of clustered {SPIONs} using silica spacers for enhanced magnetic particle imaging ({MPI})}.
\newblock \emph{\bibinfo{journal}{Nanoscale}} \textbf{\bibinfo{volume}{18}}, \bibinfo{pages}{10029--10035} (\bibinfo{year}{2026}).

\bibitem{Eppenga:1984}
\bibinfo{author}{Eppenga, R.} \& \bibinfo{author}{Frenkel, D.}
\newblock \bibinfo{title}{Monte carlo study of the isotropic and nematic phases of infinitely thin hard platelets}.
\newblock \emph{\bibinfo{journal}{Molecular Physics}} \textbf{\bibinfo{volume}{52}}, \bibinfo{pages}{1303--1334} (\bibinfo{year}{1984}).

\bibitem{Tay:2020}
\bibinfo{author}{Tay, Z.~W.}, \bibinfo{author}{Hensley, D.~W.}, \bibinfo{author}{Chandrasekharan, P.}, \bibinfo{author}{Zheng, B.} \& \bibinfo{author}{Conolly, S.~M.}
\newblock \bibinfo{title}{Optimization of drive parameters for resolution, sensitivity and safety in magnetic particle imaging}.
\newblock \emph{\bibinfo{journal}{IEEE Transactions on Medical Imaging}} \textbf{\bibinfo{volume}{39}}, \bibinfo{pages}{1724--1734} (\bibinfo{year}{2020}).

\bibitem{Rahmer:2009}
\bibinfo{author}{Rahmer, J.}, \bibinfo{author}{Weizenecker, J.}, \bibinfo{author}{Gleich, B.} \& \bibinfo{author}{Borgert, J.}
\newblock \bibinfo{title}{Signal encoding in magnetic particle imaging: properties of the system function}.
\newblock \emph{\bibinfo{journal}{BMC Medical Imaging}} \textbf{\bibinfo{volume}{9}}, \bibinfo{pages}{4} (\bibinfo{year}{2009}).

\bibitem{Kluth:2018}
\bibinfo{author}{Kluth, T.}, \bibinfo{author}{Jin, B.} \& \bibinfo{author}{Li, G.}
\newblock \bibinfo{title}{On the degree of ill-posedness of multi-dimensional magnetic particle imaging}.
\newblock \emph{\bibinfo{journal}{Inverse Problems}} \textbf{\bibinfo{volume}{34}}, \bibinfo{pages}{095006} (\bibinfo{year}{2018}).

\bibitem{Weeber2024}
\bibinfo{author}{Weeber, R.} \emph{et~al.}
\newblock \bibinfo{title}{{ESPResSo}, a versatile open-source software package for simulating soft matter systems}.
\newblock In \emph{\bibinfo{booktitle}{Comprehensive Computational Chemistry}}, \bibinfo{pages}{578--601} (\bibinfo{publisher}{Elsevier}, \bibinfo{address}{Oxford}, \bibinfo{year}{2024}), \bibinfo{edition}{first} edn.

\bibitem{Ivanov:2001}
\bibinfo{author}{Ivanov, A.~O.} \& \bibinfo{author}{Kuznetsova, O.~B.}
\newblock \bibinfo{title}{Magnetic properties of dense ferrofluids: An influence of interparticle correlations}.
\newblock \emph{\bibinfo{journal}{Physical Review E}} \textbf{\bibinfo{volume}{64}}, \bibinfo{pages}{041405} (\bibinfo{year}{2001}).

\bibitem{Elfimova:2019}
\bibinfo{author}{Elfimova, E.~A.}, \bibinfo{author}{Ivanov, A.~O.} \& \bibinfo{author}{Camp, P.~J.}
\newblock \bibinfo{title}{Static magnetization of immobilized, weakly interacting, superparamagnetic nanoparticles}.
\newblock \emph{\bibinfo{journal}{Nanoscale}} \textbf{\bibinfo{volume}{11}}, \bibinfo{pages}{21834--21846} (\bibinfo{year}{2019}).

\end{thebibliography}

\end{document}


\maketitle

\section{Supplementary Note 1: Theory of the magnetisation of multicores}\label{app:a}
A multicore of non-interacting grains can be described using a statistical mechanical framework. The energy of a multicore particle containing $N$ grains with easy axes $\vec{n}_{i}$ is given by
\begin{equation}
    \frac{U}{k_{\mathrm{B}}T} = -\left[\sum_{i=1}^{N} \xi(\vec{e}_i\cdot\vec{h})+\kappa(\vec{e}_i\cdot\vec{n}_{i})^2\right].
\end{equation}
In this equation $\vec{h}$ is the direction of the external field, $\xi=\mu_{0}\mu H/k_{\mathrm{B}}T$ is the Zeeman energy and $\kappa=KV/k_{\mathrm{B}}T$ is the anisotropy energy, both relative to the thermal energy. The partition function of a magnetic grain, $i$, with a fixed easy axis $\vec{n}_{i}$ is given by
\begin{equation}
    z_{i} = \int d\vec{e}_{i}\,\exp\left[\xi(\vec{e}_i\cdot\vec{h})+\kappa(\vec{e}_i\cdot\vec{n}_{i})^2\right].
\end{equation}
The notation $\int d\vec{e}$ means integration over all orientations of $\vec{e}$. The corresponding single-grain magnetisation, labelled $m_{1}$, is
\begin{equation}
    m_{1} = \langle \vec{e}_i\cdot \vec{h} \rangle = \frac{\partial \ln z}{\partial \xi} = \frac{\mathcal{J}_{1}}{\mathcal{J}_{0}}.
\end{equation}
The last result is known from Cregg and Bessais,\cite{Cregg1999, Kuznetsov:2018} in which
\begin{equation}\label{eqn:AppJ0}
    \mathcal{J}_{0} = \int_{0}^{1}dx\,e^{-\kappa(1-x^{2})}\cosh(\xi ux)\,I_{0}\big(\xi\sqrt{(1-x^{2})(1-u^{2})}\big),
\end{equation}
\begin{multline}\label{eqn:AppJ1}
    \mathcal{J}_{1} = \frac{\partial \mathcal{J}_{0}}{\partial\xi} = \int_{0}^{1}dx\,e^{-\kappa(1-x^{2})}\Big[\sqrt{(1-x^{2})(1-u^{2})}\cosh(\xi ux)\,I_{1}\big(\xi\sqrt{(1-x^{2})(1-u^{2})}\big) \\
    + ux\sinh(\xi ux)\,I_{0}\big(\xi\sqrt{(1-x^{2})(1-u^{2})}\big)\Big].
\end{multline}
In these equations $x = (\vec{e}_{i} \cdot \vec{n}_{i})$ and $u = (\vec{n}_{i} \cdot \vec{h})$. $I_0$ and $I_1$ are modified Bessel functions of the first kind with order zero and one, respectively.

In this case we are interested in a multicore with $N$ easy axes $\vec{n}_{i}$ that are fixed in the frame of the particle. Here, we use the convention that the easy axes are fixed and average over the field direction $\vec{h}$. This is equivalent to a multicore rotating in a fixed field. If the grains are independent and non-interacting the total partition function $Z$ can be written as a product of the individual grains' partition functions,
\begin{equation}\label{eqn:AppMulticorePartition}
    Z = \int d\vec{h}\,\prod_{i=1}^{N} z_{i}.
\end{equation}
The easy axes of the grains are fixed, and we integrate over field directions. This is equivalent to integrating over rotation of the multicore as a whole. As above, the magnetisation is given by
\begin{equation}\label{eqn:AppMulticoreMagnetisation}
    \langle m \rangle = \frac{1}{N} \frac{\partial \ln Z}{\partial \xi} =
    \frac{1}{N} \frac{\int d\vec{h}\,\sum_{i=1}^{N} m_{1,i} \prod_{j=1}^{N} z_{j}}{\int d\vec{h} \prod_{j=1}^{N}z_{j}}.
\end{equation}
This is a general expression for the magnetisation of a multicore. Each grain contributes its individual magnetisation $m_{1,i}$ weighted by $\prod_{j=1}^{N}z_{j}$ to the total magnetisation. The integration over $\vec{h}$ averages over different orientations of the multicore. We will now derive expressions for the magnetisation in the case where all the easy axes are aligned, $\vec{n}_i = \vec{n}$ (parallel texture), and in the case when the easy axes vectors are randomly distributed on a sphere (untextured).

\subsection{Parallel-textured multicores}

If all of the easy axes are aligned, then $\vec{n}_{i} = \vec{n}_{j} = \vec{n}$ and we can write,
\begin{equation}\label{eqn:AppMagnetisationAligned}
    \langle m \rangle = \frac{1}{N} \frac{\partial \ln Z}{\partial \xi} = \frac{\int d\vec{h}\, m_{1} z^{N}}{\int d\vec{h}\,z^{N}},
\end{equation}
or equivalently,
\begin{equation}
    \langle m \rangle = \frac{
    \int d\vec{h}\,\frac{\partial z}{\partial\xi}z^{N-1}}{
    \int d\vec{h}\,z^{N}
    }
    =\frac{1}{N}\frac{
    \int d\vec{h}\,\frac{\partial z^{N}}{\partial\xi}}{
    \int d\vec{h}\,z^{N}
    }.
\end{equation}
The integrands depend on $\vec{h}$ only through $u=\vec{n}\cdot\vec{h}$ and are even in $u$, so the integrals over field directions reduce to integrals over $u\in[0,1]$, which gives Eq.~(6) of the main text.

\subsection{Untextured multicores}

For untextured multicores the primary problem we have to solve is finding an expression for $\prod_{i=1}^{N} z_{i}$ in Eq.~(\ref{eqn:AppMulticoreMagnetisation}). In general this can be rewritten as an integral over a distribution of easy axes,
\begin{equation}\label{eqn:AppExactDist}
    \prod_{i=1}^{N}z_{i} = \exp\Big[\sum_{i=1}^{N}\ln z_{i}\Big]
    = \exp\Big[N\int d\vec{n}\,f(\vec{n})\,\ln z\,\Big].
\end{equation}
This equation is still exact if we choose $f(\vec{n}) = \frac{1}{2N}\sum_i\big[\delta(\vec{n}-\vec{n}_i) + \delta(\vec{n}+\vec{n}_i)\big]$. The positive and negative pairs come from the fact that the `up' and `down' orientations of the easy axes are equivalent. This function is even in $\vec{n}$. As $f(\vec{n})$ is a distribution on a sphere, we can approximate it by expanding in terms of Legendre polynomials,
\begin{equation}
    f(\vec{n}) = \frac{1}{4\pi}\sum_{\ell\,\mathrm{even}}(2\ell+1)S_{\ell}P_{\ell}(\vec{n}\cdot\vec{\nu}).
\end{equation}
Using $S_{0}=1$, $S_2 = S$ and discarding terms with $\ell \ge 4$ we have,
\begin{equation}\label{eqn:AppLegendreExpansion}
    f(\vec{n}) \simeq \frac{1}{4\pi}\left[1 + 5S\,P_{2}(\vec{n}\cdot\vec{\nu})\right].
\end{equation}
The first term is the isotropic contribution of the distribution and the second is the quadrupolar contribution. $P_2(x) = \frac{1}{2}(3x^2 - 1)$ is the second Legendre polynomial. The quantity $S$ describes how aligned the easy axes are with the director $\vec{\nu}$. For readers familiar with liquid-crystal theory, $S$ is equivalent to the scalar order parameter and is the largest eigenvalue of the uniaxial order tensor.\cite{Eppenga:1984} The director $\vec{\nu}$ is its corresponding eigenvector. We can now substitute Eq.~(\ref{eqn:AppLegendreExpansion}) into Eq.~(\ref{eqn:AppExactDist}) to give,
\begin{equation}
    \prod_{i=1}^{N}z_{i} = \exp\Bigg[\frac{N}{4\pi}\int d\vec{n}\,\ln z\, + \frac{5NS}{4\pi}\int d\vec{n}\, P_2(\vec{n} \cdot \vec{\nu}) \ln z \Bigg].
\end{equation}
The first term in the exponent is the contribution from an isotropic distribution of easy axes. The second term is also a known integral form that can be rewritten using the Funk--Hecke formula,\cite{Atkinson:2012}
\begin{equation}
    \int d\vec{n}\,P_{2}(\vec{n}\cdot\vec{\nu})\ln z = 4\pi P_{2}(\vec{\nu}\cdot\vec{h})\int_{0}^{1} du\,P_{2}(u)\ln z.
\end{equation}
The relevant quantity in this integral is the angle between the easy axis (or in this case its distribution) and the field. We have introduced the notation $u = \vec{n}\cdot\vec{h}$, the cosine of the angle between the easy axis and the field. Averaging over the angle between the preferred direction and the field, $c = \vec{\nu}\cdot\vec{h}$, we can write from Eq.~(\ref{eqn:AppMulticorePartition}),
\begin{equation}\label{eqn:AppUntexturedPartition}
     Z \simeq e^{N\mathcal{F}_{0}}\int_{0}^{1}dc\,e^{\mathcal{K}P_{2}(c)},
\end{equation}
where $\mathcal{K} = 5NS\mathcal{F}_2$, and
\begin{equation}
    \mathcal{F}_0 = \int_0^1 du\,\ln z, \qquad \mathcal{F}_2 = \int_0^1 du\,P_2(u)\ln z
\end{equation}
are the free energies associated with the $0^{\mathrm{th}}$ and $2^{\mathrm{nd}}$ moments of the Legendre expansion. Equation~(\ref{eqn:AppUntexturedPartition}) has a form analogous to that from the Maier--Saupe theory of liquid crystals.\cite{Maier:1958, Maier:1959} Finally we can calculate the magnetisation for a given value of $S$,
\begin{equation}\label{eqn:AppMagnetisationRandom}
    \langle m \rangle_{S} = \frac{1}{N}\frac{d\ln Z}{d\xi} = \mathcal{M}_{0} + 5S\mathcal{M}_{2}\langle P_{2}\rangle_{\mathcal{K}},
\end{equation}
in which
\begin{equation}
    \mathcal{M}_0 = \frac{\partial\mathcal{F}_0}{\partial\xi} = \int_0^1 du\,m_1, \qquad \mathcal{M}_2 = \frac{\partial\mathcal{F}_2}{\partial\xi}=\int_0^1 du\, P_2(u)m_1
\end{equation}
are the moments of the magnetisation associated with $\mathcal{F}_0$ and $\mathcal{F}_2$, respectively.\cite{Kuznetsov:2018} The quantity $\langle P_2\rangle_{\mathcal{K}}$ is the alignment of the preferred axis with the field and has a closed-form solution,
\begin{equation}\label{eqn:AppP2K}
    \langle P_{2}\rangle_{\mathcal{K}} = \frac{\int_{0}^{1}P_{2}(c)\,e^{\mathcal{K}P_{2}(c)}\,dc}{\int_{0}^{1}e^{\mathcal{K}P_{2}(c)}\,dc}
    = \frac{3}{4\sqrt{a}\,\mathcal{D}(\sqrt{a})} - \frac{3}{4a} - \frac{1}{2}.
\end{equation}
Here, $\mathcal{D}$ is the Dawson function, $\mathcal{D}(y)=e^{-y^{2}}\int_{0}^{y}e^{t^{2}}dt$, and $a=\frac{3}{2}\mathcal{K}$. Equation~(\ref{eqn:AppMagnetisationRandom}) is an expression for the magnetisation of a magnetic multicore with a given value of $S$.

We now need to find an average value of $S$ for each value of $N$. Fortunately, Eppenga and Frenkel have addressed this problem before,\cite{Eppenga:1984} and they find that the order parameter scales as
\begin{equation}\label{eqn:AppFrenkelOrderParameter}
    \langle S\rangle \approx \frac{1}{\sqrt{N}}\Bigg(\frac{\sqrt{3}}{2}+\frac{1}{6\sqrt{N}}\Bigg).
\end{equation}
In general, this slightly overestimates the order parameter, possibly as a result of the `premature averaging' mentioned in the article. That is, they find the order parameter of an average configuration of directors as opposed to computing the order parameter from individual configurations and then averaging the results. In general we have found this overestimates the value of $S$ found from sampling random textures by about 9\%. We can get a more accurate result by fitting an equation of the same form to values of $S$ from randomly sampled configurations,
\begin{equation}\label{eqn:AppOrderParameter}
    \langle S\rangle \approx \frac{s_1}{\sqrt{N}} + \frac{s_2}{N}.
\end{equation}
Fitting the curve, we find that $s_1=0.801$ and $s_2=0.126$ (compared to $s_1^{\mathrm{EF}}=0.866$ and $s_2^{\mathrm{EF}}=0.167$ in Eppenga--Frenkel).

\section{Supplementary Note 2: Harmonic response}\label{si:harmonics}

\begin{figure}[tbp]
    \centering
    \includegraphics[width=\linewidth]{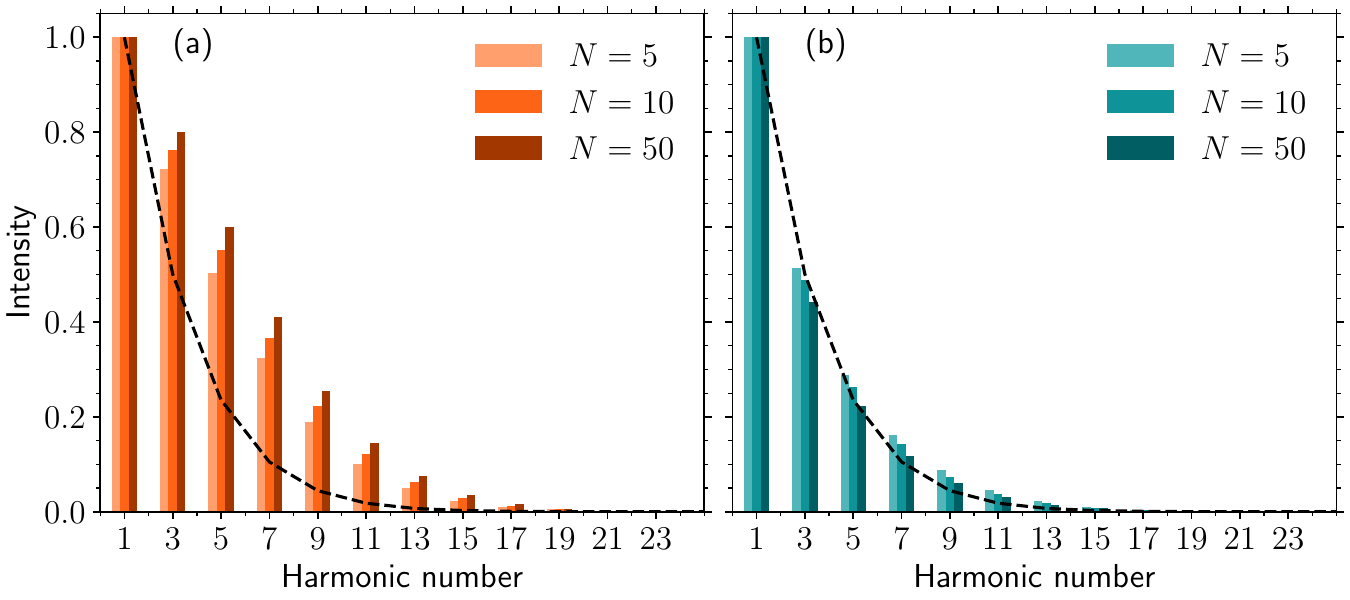}
    \caption{Harmonics of $\partial M/\partial t$ from dynamic simulations of (a) parallel-textured and (b) untextured multicores. The multicores are located at the field-free point in an AC field with $\xi_{0}=10$ and $f=25~\mathrm{kHz}$. The grains have $\kappa=5$. To make signals of different $N$ comparable, the results are normalised by the intensity of the first harmonic. The dashed line is the expected response using the Langevin magnetisation.}

    \label{fig:NIHarmonics}
\end{figure}

To gauge the harmonic response of a multicore, we measure its magnetisation in an AC field, $\xi(t) = \xi_{0}\cos(2\pi f t)$ with $\xi_{0}=10$ and $f=25~\mathrm{kHz}$, using the dynamic simulations described in Methods of the main text, with the multicore located at the field-free point ($\xi_{\mathrm{b}}=0$). The amplitude $\xi_{0}=10$ was chosen to cover the nonlinear part of the magnetisation curve. In reality, the period of an experimental drive field is typically much shorter than the Brownian rotation time of a magnetic multicore, $2\pi f\tau_{\mathrm{B}} = 5.5$--$55$ for $N=5$--$50$, and the multicore cannot rotate to follow the field. Instead, over many field cycles the multicore aligns its texture with the axis of the field, and the response is determined by the grain dipoles switching between the two minima along their easy axes. As the N\'eel relaxation time is much shorter than the field oscillation period ($f\tau_\mathrm{N\acute{e}el} \sim 0.02$ for $\kappa=5$ and $f=25~\mathrm{kHz}$), the grain moments can relax within a single field oscillation. If the N\'eel relaxation time were of a similar magnitude to the field period, we would expect the magnetic response to broaden, weakening the intensity of the higher harmonics. At realistic frequencies $f\tau_{\mathrm{N\acute{e}el}} \ll 1$, much of the benefit of texture is expected to carry over.

The time-dependent magnetisation $M(t)$, not to be confused with the static magnetisation, is averaged over independent simulations. We then compute $\partial M(t)/\partial t$, the quantity measured by an MPI machine, and take its Fourier transform. Since the multicore is at the field-free point, $M(t + 1/(2f)) = -M(t)$ and the Fourier transform contains only odd harmonics. In experiments, the first harmonic is discarded to remove direct feedthrough from the drive field, and the image is then reconstructed from the relative intensities of the higher harmonics. Information about finer spatial detail is contained in the higher harmonics, so the key measure is how many harmonics are measurable above the background noise.

Figure~\ref{fig:NIHarmonics} shows the harmonics produced in an AC field by textured (Fig.~\ref{fig:NIHarmonics}a) and untextured (Fig.~\ref{fig:NIHarmonics}b) multicores. These are compared with the expected response from an equivalent mass of particles behaving according to the Langevin curve. As expected from the magnetisation curves, the parallel-textured multicores show an increased response at all harmonics. The intensity of the harmonics is greater for multicores with larger numbers of grains, owing to the additional alignment with the field described in the main text for the magnetisation curves, although the dependence on $N$ is weaker than in the magnetisation curves. Notably, the response far exceeds the Langevin response. The untextured multicores show a similar response to Langevin particles in the third and fifth harmonics and a slightly increased response in the higher harmonics, but a much reduced response compared to the parallel-textured multicores. For example, the relative intensity of the third harmonic is $55$--$70\%$ that of the parallel case. In contrast to the parallel case, the intensity of the harmonics of untextured multicores decreases slightly with $N$, as the residual order of the easy axes, $\langle S\rangle$, decreases with $N$. Taking a detection threshold of $10^{-2}$ relative to the first harmonic, a threshold well above the statistical noise in our simulations, the Langevin response provides 5 measurable harmonics (excluding the first), untextured multicores 6 and parallel-textured multicores 8, independent of $N$. Figure~\ref{fig:NIHarmonics}a,b are plotted with $\kappa=5$, and the difference between the easy-axis architectures decreases with smaller $\kappa$. For $\kappa=3$ the difference is similar, with 8--9 measurable harmonics for parallel-textured multicores compared to 6 for untextured multicores, while for $\kappa=1$ the difference is small, 6 and 5, respectively. This is expected, as low values of $\kappa$ correspond to weak coupling of the dipole moments to the texture.

\bibliographystyle{naturemag}
\bibliography{MPI}